\documentclass[10pt,twocolumn,aps,prl,amsmath,superscriptaddress,longbibliography,notitlepage]{revtex4-2}
\usepackage{times}
\usepackage{txfonts}
\usepackage{amssymb}
\usepackage{graphicx}
\let\origdet\det
\usepackage{physics}
\let\det\origdet
\graphicspath{{./}{figures/}{../figures/}}
\newcommand{\refsdb}{Refs_Combined}
\usepackage{xcolor}
\usepackage[colorlinks,bookmarks=true,citecolor=blue,linkcolor=blue,urlcolor=blue]{hyperref}
\hypersetup{pdftitle={Exposing Open-Boundary Spectra and Complex Momenta from Bulk Measurements},pdfauthor={Ao Yang and Chen Fang}}
\newcommand{\clr}{\color{red!75!black}}
\newcommand{\BZ}{\mathrm{BZ}}
\newcommand{\OBC}{\mathrm{OBC}}

\begin{document}
\title{Exposing Open-Boundary Spectra and Complex Momenta from Bulk Measurements}

\author{Ao Yang}
\email{yangao@iphy.ac.cn}
\affiliation{Beijing National Laboratory for Condensed Matter Physics, and Institute of Physics, Chinese Academy of Sciences, Beijing 100190, China}
\affiliation{University of Chinese Academy of Sciences, Beijing 100049, China}

\author{Chen Fang}
\email{cfang@iphy.ac.cn}
\affiliation{Beijing National Laboratory for Condensed Matter Physics, and Institute of Physics, Chinese Academy of Sciences, Beijing 100190, China}

\begin{abstract}
In non-Hermitian systems, opening a boundary can reshape the bulk spectrum and introduce complex momenta, yet leaves deep-bulk dynamics unchanged.
Here we show that probing a periodic bulk with a weak static potential exposes both the open-boundary spectrum and complex momenta in the first-order variation of the retarded Green's function.
The potential scatters outgoing waves into returning ones of equal energy and spatial decay rate; temporal evolution and spatial profiles of the variation then determine this energy and the corresponding momenta.
An exact selection rule shows that this outgoing--returning pairing generally differs from open-boundary pairing, yet the two coincide along the upper envelope of the open-boundary spectrum.
With multiple scatterings, higher-order variations extend this mechanism to higher dimensions.
Because the readout acts directly on retarded Green's functions, it  extends to interacting  systems with finite-lifetime 
quasiparticles.
\end{abstract}

\maketitle
\makeatletter\addtocontents{toc}{\protect\let\protect\l@section\protect\@gobbletwo}\makeatother

{\clr\emph{Introduction.---}}
Across condensed-matter and wave physics, Hermitian band theory~\cite{Bloch1929} unites bulk and boundary: extended Bloch waves with real momenta in the Brillouin zone (BZ) govern periodic and open-boundary bulk spectra alike~\cite{Alase2017}.
Bulk measurements directly resolve this shared spectrum, as in Friedel oscillations~\cite{Friedel1958,Crommie1993} and quasiparticle interference (QPI)~\cite{Petersen1998FTSTM,Simon2011FTSTS}, where a static potential couples degenerate incident and scattered Bloch states to map out the dispersion~\cite{Hoffman2002,McElroy2003,Zhang2009QPI,Allan2012QPI}.
This picture breaks down in non-Hermitian settings~\cite{Ashida2020,Bergholtz2021,Kawabata2019}, from synthetic lattices~\cite{Weidemann2020,Xiao2020,ZhangAcoustic2021,Zhao2025} and open quantum systems~\cite{Song2019ChiralDamping,Yi2020} to interacting matter with finite-lifetime quasiparticles~\cite{Yoshida2018HeavyFermion,KoziiFu2024}.
Opening a boundary can reshape the bulk spectrum away from the periodic Bloch bands~\cite{Hatano1996,Lee2016,Xiong2018,Kunst2018} and localize eigenstates near the edges (the non-Hermitian skin effect)~\cite{Yao2018,Zhang2020Winding,Okuma2020,Hofmann2020,Gohsrich2025}, requiring complex momenta on the generalized Brillouin zone (GBZ) that encode spatial decay rates~\cite{Yokomizo2019,LeeThomale2019,KunstDwivedi2019,Yang2020aGBZ,Xue2021Amplification,Wu2022GBZ}.
The open-boundary spectrum and GBZ have been accessed experimentally by introducing edges~\cite{Helbig2020,Kim2026}, modifying the bulk Hamiltonian~\cite{Cheng2026,Zhong2026}, or projecting onto prescribed complex momenta~\cite{Wu2023,LiDynamic2024,Yang2026SpectralDeformation}.
However, despite the reshaped spectrum, opening a boundary leaves deep-bulk dynamics unchanged~\cite{Mao2021Boundary,Pavliuk2026DOS}, since interior waves propagate identically under different boundary conditions before reaching distant edges.
Does bulk dynamics already contain the open-boundary spectrum and complex momenta, and if so, how can bulk measurements expose them?

In a clean bulk, nonzero-velocity modes propagate away,  so late-time local signals retain only zero-velocity modes, i.e., isolated complex saddle points~\cite{Longhi2013Convective,Longhi2019Probing,Zhou2024Response,Yang2025EdgeDynamics,Xue2026EdgeDynamics}, hiding the rest of the spectrum.
Resolving these escaping modes thus requires scattering them back, as in Hermitian QPI, where momentum transfer pairs counter-propagating waves into standing waves~\cite{Wang2003QPI,Capriotti2003,Dahm2014QPISelfEnergy,Zhang2019QPI,Yang2025QPI}.
Indeed, beyond inducing bound states~\cite{Hatano1997,Liu2020Impurity,Fang2023,Yang2025BoundGeometry,Yang2026AIC}, local scatterers in non-Hermitian media reorganize bulk wave interference~\cite{Longhi2015Transparency,Zhang2023Directional} and generate new dynamical poles~\cite{Yang2026DynamicalPoles}. 
Yet it remains open how to isolate individual continuum modes from such scattering.

In this Letter, we show that probing a periodic bulk with a weak static potential exposes open-boundary energies and complex momenta in the first-order variation of the retarded Green's function.
Momentum transfer induced by potential scattering pairs outgoing and returning waves of equal complex energy and spatial decay rate, mirroring open-boundary standing waves without a physical edge.
For each resolved pair, temporal evolution and spatial profiles of the variation respectively determine the complex energy and momenta. 
Yet unlike the Hermitian case,  this outgoing--returning pairing need not coincide with the open-boundary pairing everywhere.
We give an exact selection rule for the former, and prove that the two coincide on the upper envelope of the open-boundary spectrum.

Higher dimensions require multiple scatterings---and thus higher-order variations---to balance group velocities, which is guaranteed at regular energies whenever the amoeba density of states~\cite{Wang2024Amoeba} is positive.
Finally, because our framework is formulated directly in terms of retarded Green's functions, it extends naturally to interacting many-body systems with finite-lifetime quasiparticles~\cite{Micallo2023,Lehmann2024,Okuma2021Quasiparticle}, where these variations are mapped onto multipoint dynamical correlations.

{\clr\emph{Variation of the retarded Green's function.---}}
Consider a translation-invariant single-band non-Hermitian chain probed by a weak static onsite potential, $H_g=H_0+gV$, where $H_0=\sum_k h(k)|k\rangle\langle k|$, $V=\sum_x v_x|x\rangle\langle x|$, and $g$ controls the probe strength.
Its retarded Green's function is $G_g(x',x;t)=-i\Theta(t)\langle x'|e^{-iH_gt}|x\rangle$; throughout, we consider $t>0$ and take the thermodynamic limit before the long-time limit, precluding waves from wrapping around a finite periodic ring.

\begin{figure*}[t]
\centering
\includegraphics[width=\textwidth]{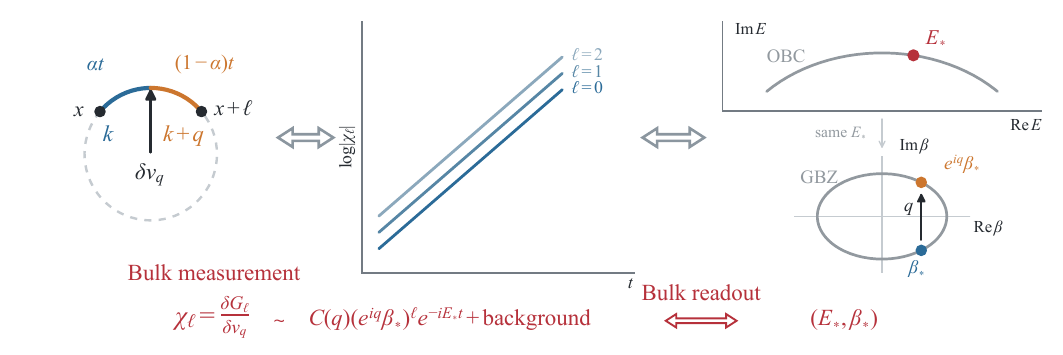}
\caption{\textbf{Exposing open-boundary energies and complex momenta from the first-order variation of the retarded Green's function.}
Left: a weak static potential component $\delta v_q$ transfers momentum $q$ between two propagation segments at $k$ and $k+q$ of durations $\alpha t$ and $(1-\alpha)t$ inside a periodic bulk (dashed circle).
Center: when the background is negligible at late times, the common temporal slope and successive spatial offsets of $\log|\chi_\ell|$ determine $\operatorname{Im}E_*$ and $\log|\beta_*|$.
Right: combined with temporal and spatial phases, this readout yields the exposed open-boundary energy $E_*$ and its GBZ complex-momentum pair $(\beta_*, e^{iq}\beta_*)$, as summarized at the bottom.
}
\label{fig:overview}
\end{figure*}

To first order in $g$, $G_g=G_0+\delta G+O(g^2)$, where $\delta G(x',x;t)=g\left.\partial_gG_g(x',x;t)\right|_{g=0}$ is the first-order variation of the bulk response.
At fixed separation $\ell=x'-x$, Fourier transforming over the source coordinate $x$ gives $\delta G_\ell(q,t)=\sum_x e^{-iqx}\delta G(x+\ell,x;t)=\delta v_q\,\chi_\ell(q,t)$ with $\delta v_q=g\sum_x e^{-iqx}v_x$ (for instance, a single point defect $v_x=\delta_{x,0}$ probes all $q$ simultaneously with $\delta v_q=g$, whereas a periodic potential selects an individual $q$).
The variation kernel reads (Fig.~\ref{fig:overview})
\begin{equation}
\chi_\ell(q,t)
=
-t e^{iq\ell} \int_0^1d\alpha
\int_{\mathrm{BZ}}\frac{dk}{2\pi}\,
e^{-it\Phi(k,\alpha)}e^{ik\ell},
\label{eq:time-response}
\end{equation}
where $\Phi(k,\alpha)=(1-\alpha)h(k+q)+\alpha h(k)$ describes propagation at momentum $k$ for duration $\alpha t$, a momentum transfer $q$ at the probe, and propagation at $k+q$ for $(1-\alpha)t$.

Keeping $\ell$ and $q$ fixed, interior stationary points ($\partial_\alpha\Phi=\partial_k\Phi=0$) as $t\to\infty$ satisfy
\begin{equation}
\begin{aligned}
E_* \equiv h(k_*+q)&=h(k_*),\\
(1-\alpha_*)\partial_k h(k_*+q)+\alpha_*\partial_k h(k_*)&=0,
\end{aligned}
\label{eq:return-condition}
\end{equation}
with generally complex $k_*$ and $\alpha_*$.

In Eq.~\eqref{eq:return-condition}, the two segments share the complex energy $E_*$ while their displacements cancel at order $t$, returning the wave to finite separation $\ell$.
For nonzero $q\in\mathrm{BZ}$, the paired modes $\beta_*=e^{ik_*}$ and $e^{iq}\beta_*$ generally leave the unit circle yet satisfy $|\beta_*|=|e^{iq}\beta_*|$, placing them on the auxiliary generalized Brillouin zone (aGBZ)~\cite{Yang2020aGBZ}.
In unperturbed bulk dynamics, by contrast, long-time signals under periodic and open boundaries alike~\cite{Mao2021Boundary} collapse onto zero-velocity saddles ($\partial_k h=0$)~\cite{Longhi2013Convective,Longhi2019Probing}.
Here, scattering off the probe acts as a virtual internal boundary where amplification along one leg balances decay along the other, exposing boundary-like standing-wave dynamics inside the bulk.

However, not every solution of Eq.~\eqref{eq:return-condition} appears in $\chi_\ell(q,t)$,  because complex saddles contribute only if selected by the integration contour without mutual cancellation, as we determine via analytic continuation~\cite{Yang2026DynamicalPoles} in the next section.
Meanwhile, the endpoints $\alpha=0,1$ reduce to the unperturbed propagator $\int dk\,e^{-ih(k)t}$ and produce an algebraic background governed by the clean dominant saddle point (DSP) energy $E_{\mathrm{DSP}}$~\cite{Longhi2019Probing,Yang2025EdgeDynamics,Xue2026EdgeDynamics}.
For generic nonzero $q$, a contributing saddle $(E_*,\beta_*)$, whose $(k,\alpha)$ Gaussian prefactor $t^{-1}$ cancels the prefactor $t$ in Eq.~\eqref{eq:time-response}, yields the long-time form
\begin{equation}
\chi_\ell(q,t)
\sim
B_\ell(q)t^{-1/2}e^{-iE_{\mathrm{DSP}}t}
+
C(q)\bigl[e^{iq}\beta_*\bigr]^\ell e^{-iE_*t},
\label{eq:long-time-response}
\end{equation}
with $C(q)\neq 0$ independent of $t$ and $\ell$.
Whenever a single scattering contribution dominates at late times, $(E_*,\beta_*)$ follows directly from
\begin{equation}
E_*=\lim_{t\to\infty}i\partial_t\log\chi_\ell(q,t),
\qquad
\beta_*=e^{-iq}\lim_{t\to\infty}
\frac{\chi_{\ell+1}(q,t)}{\chi_\ell(q,t)},
\label{eq:readout}
\end{equation}
whereas competing or subleading contributions obey the same time-derivative and spatial-ratio relations once resolved from the background (Fig.~\ref{fig:overview}).

{\clr\emph{Outgoing--returning selection rule.---}}
We recast the long-time behavior of $\chi_\ell(q,t)$ via its Laplace transform $\chi_\ell(q,z)=\int_0^\infty e^{izt}\chi_\ell(q,t)\,dt$ for $\operatorname{Im}z>\max_{k\in\mathrm{BZ}}\operatorname{Im}h(k)$, which takes the form of the QPI kernel~\cite{Wang2003QPI,Capriotti2003},
\begin{equation}
\chi_\ell(q,z)=\oint_{|\beta|=1}\frac{d\beta}{2\pi i\beta}\,\frac{(e^{iq}\beta)^\ell}{[z-h(\beta)][z-h(e^{iq}\beta)]},
\label{eq:frequency-response}
\end{equation}
with $\beta=e^{ik}$.
In the time domain, simple poles $(z-E)^{-1}$ produce pure exponentials $e^{-iEt}$, whereas branch points $(z-E)^{-1/2}$ produce $t^{-1/2}e^{-iEt}$ tails; since $(e^{iq}\beta)^\ell$ introduces no singularity, we set $\ell=0$ below.
Expanding Eq.~\eqref{eq:frequency-response} in real space expresses $\chi_0(q,z)$ as a sum over round trips between site $0$ and site $m$,
\begin{equation}
\chi_0(q,z)=\sum_{m\in\mathbb{Z}} e^{iqm} G_0(-m;z)\,G_0(m;z),
\label{eq:round-trip}
\end{equation}
where $G_0(x;z)=\oint_{|\beta|=1}\frac{d\beta}{2\pi i\beta}\frac{\beta^x}{z-h(\beta)}$ is the unperturbed propagator.

In Hermitian QPI at $z=\omega+i0^+$, the retarded shift $+i0^+$ sends right-moving waves with $\partial_k h>0$ to $|\beta|<1$ in $G_0(x>0;z)$ and left-moving waves with $\partial_k h<0$ to $|\beta|>1$ in $G_0(x<0;z)$, so Eq.~\eqref{eq:round-trip} pairs counter-propagating modes into Bloch standing waves on $|\beta|=1$~\cite{Yang2025QPI}.
A general non-Hermitian band $h(\beta)=\sum_{r=-M}^{N}t_r\beta^r$ ($M,N\ge1$, $t_{-M}t_N\ne0$) exhibits the same directional splitting at large $\operatorname{Im}z$: closing the contour places the $M$ right-moving branches $I=\{j:\lim_{\eta\to+\infty}\beta_j(i\eta)=0\}$ inside $|\beta|=1$ into $G_0(x>0;z)$, and the $N$ left-moving branches $I^c$ with $\lim_{\eta\to+\infty}|\beta_j(i\eta)|=\infty$ outside into $G_0(x<0;z)$~\cite{Yang2026DynamicalPoles}.
Unlike in Hermitian bands, however, continuing $z$ downward from $+i\infty$ allows branches in $I$ and $I^c$ to cross the unit circle while retaining their directional roles as right- and left-moving modes.

Standing-wave interference in Eq.~\eqref{eq:round-trip} then extends off the unit circle.
Each nonzero round trip pairs a right-moving mode $\beta_i\in I$ with a left-moving mode $\beta_j\in I^c$ via $(e^{\pm iq}\beta_i/\beta_j)^{|m|}$, whereas modes from the same sector propagate one way and never pair.
Summing over $m$ builds a resonant standing wave whenever the round-trip factor reaches unity, $e^{\pm iq}\beta_i(E_*)=\beta_j(E_*)$, generating the $q$-dependent scattering poles in Eq.~\eqref{eq:long-time-response}.

This establishes our \emph{outgoing--returning selection rule}: every singularity of $\chi_0(q,z)$ requires a collision between $I$ and $I^c$.
For generic nonzero $q$, opposite-sector collisions $h(\beta_*)=h(e^{iq}\beta_*)=E_*$ produce $q$-dependent simple poles that trace out a \emph{bulk-scattering spectrum}, whereas opposite-sector coalescences within $G_0$ at $\partial_\beta h(\beta_s)=0$ produce the $q$-independent branch points behind the $t^{-1/2}$ background in Eq.~\eqref{eq:long-time-response}.
Here retarded propagation at $t>0$ anchors the root labels at $+i\infty$, and for the advanced Green's function at $t<0$, they are anchored at $-i\infty$.

{\clr\emph{Exposing open-boundary spectra.---}}
This bulk selection rule need not coincide with the open-boundary condition across the entire spectrum.
Under open boundaries, matching boundary conditions at the two ends pairs the central modes ordered by instantaneous modulus, $|\beta_1(E)|\le\cdots\le|\beta_M(E)|=|\beta_{M+1}(E)|\le\cdots\le|\beta_{M+N}(E)|$, which defines $\sigma_{\mathrm{OBC}}$ and the GBZ~\cite{Yokomizo2019,Yang2020aGBZ}, whereas bulk-scattering poles pair one mode from $I$ with one from $I^c$ using labels fixed at $+i\infty$.

\begin{figure}[t]
\centering
\includegraphics[width=\columnwidth]{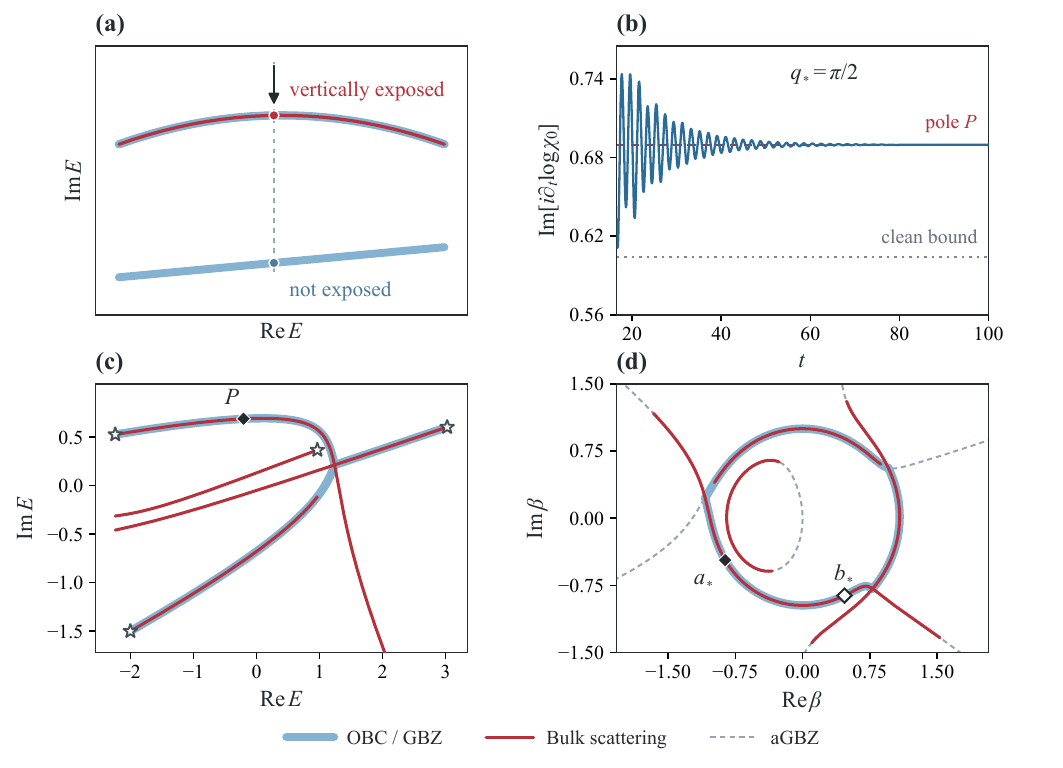}
\caption{\textbf{Vertical exposure, outgoing--returning selection, and bulk readout.}
(a) Schematic of vertical exposure: along a downward vertical ray $E+i\tau$, the upper OBC branch is encountered first and is exposed in bulk scattering (blue ribbon with crimson overlay), whereas the lower branch is shadowed (blue ribbon only).
(b--d) Results for $h(\beta)=\beta^{-2}+\beta^{-1}+(1+i/2)\beta^2$.
(b) Unfiltered instantaneous growth rate $\operatorname{Im}[i\partial_t\log\chi_0(q_*,t)]$ at $q_*=\pi/2$ (blue), converging to the exposed pole $P$ ($\operatorname{Im}E_*\approx0.690$, crimson dashed line) above the highest clean branch point ($\max_s\operatorname{Im}E_s\approx0.604$, gray dotted line).
(c) Complex energy spectrum and (d) complex-$\beta$ plane showing the auxiliary GBZ (gray dashed curves), the OBC spectrum and GBZ (wide blue ribbons), and the bulk-scattering spectrum and pair endpoints (crimson curves).
Stars in (c) mark the clean branch points $\partial_\beta h(\beta_s)=0$; diamonds mark the energy $P$ and GBZ root pair $(a_*,b_*=e^{iq_*}a_*)$ extracted from the late-time variation kernel over $t\in[140,160]$.}
\label{fig:hn-reconstruction}
\end{figure}

Crucially, the two conditions coincide on the upper envelope of $\sigma_{\mathrm{OBC}}$.
We call an open-boundary energy $E\in\sigma_{\mathrm{OBC}}$ \emph{vertically exposed} if no other point of $\sigma_{\mathrm{OBC}}$ lies directly above it in the complex-energy plane [Fig.~\ref{fig:hn-reconstruction}(a)],
\begin{equation}
E+i\tau\notin\sigma_{\mathrm{OBC}}, \qquad \forall\tau>0.
\label{eq:vertically-exposed}
\end{equation}
Generically, every vertically exposed energy $E\in\sigma_{\mathrm{OBC}}$ is a singularity of $\chi_0(q,z)$ at a real transfer $q$ together with its GBZ pair, and conversely every singularity of $\chi_0(q,z)$ lies on or vertically below a vertically exposed point of $\sigma_{\mathrm{OBC}}$~\cite{SupMat}.
Taking the upper envelope of resolved singularities across $q$ at each $\operatorname{Re}E$ thus filters out interior scattering-only poles, while maximizing the asymptotic growth rate of $\chi_0(q,t)$ over $q$ directly yields $\max_{E\in\sigma_{\mathrm{OBC}}}\operatorname{Im}E$.

To see why this correspondence holds, view the upward shift $z=E+i\tau$ ($\tau>0$) as adding uniform damping $H_0\to H_0-i\tau$ across the lattice.
At strong damping ($\tau\gg 1$), spatial amplification is suppressed: all $M$ right-moving modes in $I$ sit at $|\beta|\ll 1$ and all $N$ left-moving modes in $I^c$ at $|\beta|\gg 1$, separated by a radial gap that forbids both OBC states and outgoing--returning collisions.
As $\tau$ decreases along the vertical ray [Fig.~\ref{fig:hn-reconstruction}(a)], the inner sector $I$ expands and the outer sector $I^c$ contracts.
Their very first contact $\tau_0$ must pair the outermost mode of $I$ with the innermost mode of $I^c$, namely the central roots $(\beta_M,\beta_{M+1})$, making $E+i\tau_0$ simultaneously the highest OBC point on that ray and a singularity of $\chi_0$ at $q=\arg(\beta_{M+1}/\beta_M)$.
Hence any vertically exposed $E\in\sigma_{\mathrm{OBC}}$ occurs at $\tau_0=0$ and is exposed in  $\chi_0$, whereas any singularity of $\chi_0$ at $E$ requires prior contact at some $\tau_0\ge 0$ and lies on or below $E+i\tau_0$.
Once $\tau$ passes below this upper sheet ($\tau_0>0$), moduli from $I$ and $I^c$ can interleave, yielding both non-central scattering-only poles and shadowed OBC-only points whose central roots share the same sector label and cancel.
Even in this shadowed regime, the regular bulk-scattering locus for any $h(\beta)$ can be determined semi-algebraically without path-by-path branch tracking (see \hyperref[sec:end-matter]{End Matter}).

When no branch is shadowed, as in the Hatano--Nelson chain~\cite{Hatano1996,SupMat}, $\chi_\ell$ exposes the entire OBC spectrum and GBZ.
Figure~\ref{fig:hn-reconstruction}(b--d) illustrates a multi-branch model, $h(\beta)=\beta^{-2}+\beta^{-1}+(1+\tfrac{i}{2})\beta^2$: the bulk-scattering and OBC/GBZ loci coincide along all vertically exposed branches, while below the upper sheet they can split into shadowed OBC-only segments and interior scattering-only branches [Fig.~\ref{fig:hn-reconstruction}(c,d)].
Any exposed pole above $E_{\mathrm{DSP}}$ and competing poles, such as $P$ at $q_*=\pi/2$, dominates the unfiltered late-time kernel [Fig.~\ref{fig:hn-reconstruction}(b)], so Eq.~\eqref{eq:readout} directly recovers both $E_*$ and its GBZ pair $(a_*,b_*)=(\beta_*,e^{iq_*}\beta_*)$ [diamonds in Fig.~\ref{fig:hn-reconstruction}(c,d)].

{\clr\emph{Higher-dimensional extension.---}}
In $d>1$ dimensions, a single scattering event generally cannot close a round trip because two equal-energy group velocities $\nabla_{\mathbf k}h(\mathbf k)$ and $\nabla_{\mathbf k}h(\mathbf k+\mathbf q)$ need not be collinear [cf.\ Eq.~\eqref{eq:return-condition}].
Higher-order variations $\left.\frac{1}{m!}\partial_g^mG_g(z)\right|_{g=0}=G_0(z)[VG_0(z)]^m$ overcome this geometric obstruction by combining $m$ momentum transfers $\mathbf q_1,\ldots,\mathbf q_m$ to close a multi-segment loop.
At fixed separation $\boldsymbol\ell=\mathbf x'-\mathbf x$, with cumulative transfers $\mathbf Q_i=\sum_{j=1}^i\mathbf q_j$ ($\mathbf Q_0=\mathbf 0$), the ordered variation kernel reads
\begin{equation}
\chi_{\boldsymbol\ell}^{[m]}(\mathbf q_1,\ldots,\mathbf q_m;z)
=
\int_{\mathrm{BZ}}\frac{d^d\mathbf k}{(2\pi)^d}\,
e^{i(\mathbf k+\mathbf Q_m)\cdot\boldsymbol\ell}
\prod_{i=0}^{m}\frac{1}{z-h(\mathbf k+\mathbf Q_i)}.
\label{eq:hd-ordered-kernel}
\end{equation}
A static probe sums Eq.~\eqref{eq:hd-ordered-kernel} over all $m!$ orderings of $\{\mathbf q_j\}$, e.g., $\chi_{\boldsymbol\ell}^{[2]}(\mathbf q_1,\mathbf q_2;z)+\chi_{\boldsymbol\ell}^{[2]}(\mathbf q_2,\mathbf q_1;z)$ for $m=2$; 
below we focus on a constituent ordered kernel $\chi_{\boldsymbol\ell}^{[m]}$.

In the time domain, propagating along segment $i$ for duration $\alpha_i t$ ($\sum_{i=0}^m\alpha_i=1$) generalizes Eq.~\eqref{eq:return-condition} to $h(\mathbf k_*+\mathbf Q_i)=E_*$ ($i=0,\ldots,m$) and the velocity balance $\sum_{i=0}^m\alpha_{i,*}\nabla_{\mathbf k}h(\mathbf k_*+\mathbf Q_i)=\mathbf 0$ with generally complex $\mathbf k_*$ and $\alpha_{i,*}$; for a single resolved mode, varying $\boldsymbol\ell$ along $d$ independent directions determines $\boldsymbol\beta_*=e^{i\mathbf k_*}$.

The existence and required order $m$ of such real-transfer loops follow from the amoeba formulation~\cite{Wang2024Amoeba,Hu2025Uniform}, which defines the geometry-independent amoeba spectrum and GBZ in $d>1$.
For spatial decay rates $\boldsymbol\mu=\log|\boldsymbol\beta|$, minimizing the Ronkin function~\cite{Passare2004Ronkin,Wang2024Amoeba,Xing2026Geometry}
\begin{equation}
R(E,\boldsymbol\mu)=\int_{\mathrm{BZ}}\frac{d^d\mathbf k}{(2\pi)^d}\log|E-h(\mathbf k-i\boldsymbol\mu)|
\label{eq:ronkin-function}
\end{equation}
yields the amoeba decay vector $\boldsymbol\mu_*(E)$ and places the equal-energy modes $\boldsymbol\beta_i=e^{\boldsymbol\mu_*+i\mathbf k_i}$ of $h(\mathbf k_i-i\boldsymbol\mu_*)=E$, with velocities $\mathbf v_i=\nabla_{\mathbf k}h(\mathbf k_i-i\boldsymbol\mu_*)\in\mathbb C^d$, on the amoeba GBZ.

Because these equal-energy modes share the decay vector $\boldsymbol\mu_*(E)$, real momentum transfers $\mathbf Q_i=\mathbf k_i-\mathbf k_0$ scatter directly between them.
If all such modes shared a common nonzero complex velocity projection, drift along that projection would persist through every scattering event and prevent any return.
At any regular energy, a positive amoeba density of states $\rho_R(E)=(2\pi)^{-1}\Delta_E R(E,\boldsymbol\mu_*(E))$ ($\Delta_E=\partial_{\operatorname{Re}E}^2+\partial_{\operatorname{Im}E}^2$) rules out precisely this obstruction.
The displacements of at most $d+1$ segments can then cancel at a stationary point, forming a candidate return loop with $m\le d$ scatterings.

Analytic continuation from $\operatorname{Im}z\gg 1$ again selects which stationary loops contribute, exposing every regular vertically exposed energy of the amoeba spectrum in an ordered kernel of order $m\le d$.
Beyond exposed boundaries, explicit 2D models confirm that suitable channels also access interior points~\cite{SupMat}, and we conjecture that variations of order $m\le d$ suffice to expose all regular interior energies with $\rho_R(E)>0$.

{\clr\emph{Many-body extension and discussion.---}}
Because this pole selection and spatial readout act directly on the retarded single-particle Green's function, our framework extends naturally from tight-binding lattices to open or interacting many-body systems.
Even in a Hermitian setting, bath couplings or interactions generate a retarded self-energy $\Sigma(k,z)$ in $G_0(k,z)=[z-\varepsilon_0(k)-\Sigma(k,z)]^{-1}$, endowing quasiparticles with an effective complex dispersion $h_{\mathrm{eff}}(k,z)=\varepsilon_0(k)+\Sigma(k,z)$~\cite{Yoshida2018HeavyFermion,Yi2020,KoziiFu2024}.
Under a weak static potential coupled to local density $\hat n_x=\hat c_x^\dagger\hat c_x$, differentiating Dyson's equation joins two dressed propagators through a dimensionless vertex factor $\gamma_q(\beta,z)$ in Eq.~\eqref{eq:frequency-response}, capturing how interactions renormalize the probe coupling and reducing to $\gamma_q=1$ when $\left.\partial_g\Sigma_g\right|_{g=0}=0$ (see \hyperref[sec:end-matter]{End Matter}).
Crucially, because the collision energy and the spatial factor $(e^{iq}\beta_*)^\ell$ stem solely from the two propagators $G_0$, any locally analytic, nonvanishing vertex only reweights the residue of a resolved quasiparticle collision and cancels out between adjacent separations in Eq.~\eqref{eq:readout}.
Hermitian open or correlated chains with reservoir engineering~\cite{Metelmann2015,Yi2020} or asymmetric scattering~\cite{Micallo2023,Lehmann2024} can thus realize direction-dependent quasiparticle lifetimes whose effective nonreciprocal bands host non-Bloch momenta $|\beta_*|\ne 1$~\cite{Okuma2021Quasiparticle} directly accessible to bulk readout~\cite{SupMat}.

Beyond first order, each derivative with respect to the density probe inserts a local operator $\hat n_x$, mapping the $m$-th order variation onto retarded $(m+2)$-point dynamical correlations~\cite{MartinSchwinger1959,Hedin1965} of field content $\hat c\hat c^\dagger\hat n_1\cdots\hat n_m$.
When vertex corrections up to order $m$ vanish, these variations reduce to dressed propagation chains $G_0[VG_0]^m$ of the same form as Eq.~\eqref{eq:hd-ordered-kernel}, linking this bulk readout to correlation spectroscopy~\cite{Knap2013Ramsey,Pedernales2014,Xin2017} and quantum-simulation protocols for retarded Green's functions~\cite{Kreula2016,Kokcu2024}.

Taken together, our results show that open-boundary spectra and complex momenta are encoded in standing-wave loops of bulk scattering, exposed without physical edges.
For multiband non-Hermitian Green's functions~\cite{Hu2023Green}, the same spatial ratio in Eq.~\eqref{eq:readout} cancels orbital matrix elements of a resolved collision between adjacent unit cells just like a smooth vertex factor, while the dynamical role of singular vertices in strongly correlated matter remains an open question.
In synthetic photonic, acoustic, topolectrical, and ultracold-atom lattices~\cite{Weidemann2020,Helbig2020,Xiao2020,ZhangAcoustic2021,Zhao2025}, first-order readout requires only a weak local perturbation and bulk response measurements prior to finite-size wrap-around, offering an accessible bulk route to non-Bloch physics across single-particle and many-body settings.

\bibliographystyle{apsrev4-2}
% Let the build environment locate REVTeX's generated Notes database.
% Preserve the APS controls, including long bibliography titles.
\makeatletter
\@booleanfalse\bibliographystyle@sw
\makeatother
\bibliography{\refsdb}

% End Matter 
\clearpage
\section*{End Matter}
\label{sec:end-matter}

In this End Matter, we present a semi-algebraic algorithm for the bulk-scattering spectrum and illustrate it for the model in Fig.~\ref{fig:hn-reconstruction}.
We then describe the many-body variation kernel, its local collision residue, and the density-insertion structure of higher-order variations.

\subsection*{Bulk-scattering selection algorithm}

For any 1D dispersion $h(\beta)=\sum_{r=-M}^{N}t_r\beta^r=\beta^{-M}P(\beta)$ of degree $d=M+N$, equal-modulus collisions $h(a)=h(ua)=E$ at momentum transfer $u=e^{iq}\ne1$ form an algebraic set determined by
\begin{equation}
Q(a,u)=\sum_{\substack{r=-M\\r\ne0}}^{N}t_r a^{r+M}\,\frac{1-u^r}{1-u}=0,\qquad E=h(a),
\label{eq:agbz-polynomial}
\end{equation}
or equivalently $\operatorname{Res}_\beta[P(\beta)-E\beta^M,P(u\beta)-Eu^M\beta^M]=0$.
Whereas the OBC spectrum selects candidates whose colliding pair $(a,ua)$ occupies the central modulus ranks $(M,M+1)$, outgoing--returning selection can be determined semi-algebraically without path-by-path continuation via the following three-step algorithm~\cite{SupMat}:

\smallskip
\noindent\textbf{Algorithm} (\emph{Semi-algebraic bulk-scattering spectrum and root locus}):
\begin{enumerate}
\item \textbf{Build sector-sheet atlas (once per $h$):}
Solve $\partial_\beta h(\beta_s)=0$ for the critical values $\mathcal{D}=\{E_s=h(\beta_s)\}$ and sort their distinct real parts $c_1<\cdots<c_K$ ($c_0=-\infty,c_{K+1}=+\infty$).
Each vertical strip $S_k=\{z:c_k<\operatorname{Re}z<c_{k+1}\}$ is simply connected and free of critical values, so its preimage $h^{-1}(S_k)$ splits into $d$ disjoint sheet domains $\{\Omega_{k,j}\}_{j=1}^{d}$.
At a single high reference energy $z_k\in S_k$ with $\operatorname{Im}z_k>\sum_r|t_r|$, solve $h(\beta)=z_k$ and assign the permanent label $I(\Omega_{k,j})=1$ (selected, $I$) if the root in $\Omega_{k,j}$ satisfies $|\beta|<1$, and $0$ ($I^c$) otherwise (boundary lines $\operatorname{Re}z=c_k$ inherit labels from the adjacent strip to the right).
\item \textbf{Generate algebraic collision candidates:}
For non-identity $u=e^{iq}\in S^1$ (or eliminating $u$ via $|b|^2=|a|^2$), solve Eq.~\eqref{eq:agbz-polynomial} to obtain the candidate pairs $(a,b=ua)$ and energies $E=h(a)=h(b)$.
\item \textbf{Query sheet labels and filter residues:}
For each regular candidate $(E,u)$ ($E\notin\mathcal{D}$ and $a\partial_\beta h(a)\ne b\partial_\beta h(b)$), read off the sector labels $I(a),I(b)\in\{0,1\}$ directly from the strip domains $\Omega_{k,j}$ containing $a$ and $b$, and evaluate the total collision residue
\begin{equation}
R_0(E,u)=\sum_{a:\,h(a)=h(ua)=E}\frac{I(ua)-I(a)}{a\partial_\beta h(a)-ua\,\partial_\beta h(ua)}.
\label{eq:total-residue}
\end{equation}
Retain $E$ in the regular bulk-scattering spectrum and $\{(a,ua):I(a)\ne I(ua)\}$ in the bulk-scattering root locus if and only if $R_0(E,u)\ne0$ (for a single colliding pair, simply $I(a)\ne I(ua)$).
\end{enumerate}

Applying this procedure to $h(\beta)=\beta^{-2}+\beta^{-1}+(1+\tfrac{i}{2})\beta^2$ in Fig.~\ref{fig:hn-reconstruction} is particularly transparent at $q_*=\pi/2$ ($u=i$).
Since $u^2=-1$, the $\beta^{\pm2}$ terms in $h(\beta)+h(i\beta)=2E$ cancel identically, giving $\beta=(1-i)/(2E)$ and reducing $h(\beta)=E$ to the quartic equation
\begin{equation}
8E^4+4E^3-(2+i)=0.
\label{eq:quartic-pi2}
\end{equation}
Checking the four roots against the central-rank and sector-label criteria reproduces Fig.~\ref{fig:hn-reconstruction}(c,d): $E_*\simeq-0.205+0.690i$ (point $P$) and $E_2\simeq-0.030-0.693i$ pair central ranks $(2,3)$ with $I(a)\ne I(ia)$ (both OBC and bulk-scattering), whereas $E_{\mathrm{sc}}\simeq0.623+0.082i$ and $E_4\simeq-0.887-0.078i$ pair non-central ranks $(3,4)$ and $(1,2)$ with $I(a)\ne I(ia)$ (scattering-only).
Conversely, at $q=3\pi/4$, $E_{\mathrm{O}}\simeq1.196+0.140i$ pairs central ranks $(2,3)$ with $I(a)=I(ua)=0$ after crossing the upper sheet, yielding an OBC-only point where $R_0=0$.

\subsection*{Many-body quasiparticle response}
Consider a translation-invariant many-body system $\widehat H_0$ probed by a weak static potential coupled to local density, $\widehat H_g=\widehat H_0+g\widehat V$ with $\widehat V=\sum_x v_x\hat n_x$ and $\hat n_x=\hat c_x^\dagger\hat c_x$.
For fermions, the retarded single-particle Green's function is $G_g(x',x;t)=-i\Theta(t)\langle\{\hat c_{x'}(t),\hat c_x^\dagger(0)\}\rangle$ with $\hat c_x(t)=e^{i\widehat H_gt}\hat c_xe^{-i\widehat H_gt}$ (replacing the anticommutator by a commutator for bosons).
In the unperturbed system ($g=0$), interactions or bath couplings yield the Dyson propagator $G_0(\beta,z)=[D(\beta,z)]^{-1}$ with $D(\beta,z)=z-\varepsilon_0(\beta)-\Sigma(\beta,z)$ ($\beta=e^{ik}$).

Expanding $G_g^{-1}(z)=G_0^{-1}(z)-gV-\Delta\Sigma_g(z)$ to first order in $g$ gives $\delta G(z)=gG_0(z)\Gamma_V(z)G_0(z)$, where $\Gamma_V(z)=V+\left.\partial_g\Sigma_g(z)\right|_{g=0}$ is the dressed density vertex.
At fixed separation $\ell=x'-x$, the first-order variation kernel reads
\begin{equation}
\chi_\ell(q,z)=\oint_{\mathcal C_z}\frac{d\beta}{2\pi i\beta}\,(e^{iq}\beta)^\ell G_0(\beta,z)\,\gamma_q(\beta,z)\,G_0(e^{iq}\beta,z),
\label{eq:em-manybody-kernel}
\end{equation}
where $\mathcal C_z$ is the integration contour continued from $|\beta|=1$ at $\operatorname{Im}z\gg 1$ and $\gamma_q(\beta,z)$ is the dimensionless vertex at momentum transfer $q$ ($\gamma_q=1$ when $\left.\partial_g\Sigma_g\right|_{g=0}=0$).
Suppose two simple roots $a_*,b_*=e^{iq}a_*$ of $D(\beta,E_*)=0$ with opposite sector labels $I(a_*)\ne I(b_*)$ collide transversely at $z=E_*$, where $D$ and $\gamma_q$ are locally analytic and $\gamma_q(a_*,E_*)\ne 0$.
Pinching $\mathcal C_z$ between $\beta_a(z)\to a_*$ and $e^{-iq}\beta_b(z)\to a_*$ yields a simple pole $R_{\ell,*}(q)/(z-E_*)$ with residue
\begin{equation}
\begin{aligned}
R_{\ell,*}(q)&=\frac{I(a_*)-I(b_*)}{a_*\mathcal J_*}\,(e^{iq}a_*)^\ell\gamma_q(a_*,E_*),\\
\mathcal J_*&=\partial_\beta D(a_*,E_*)\,\partial_z D(b_*,E_*)\\
&\quad-e^{iq}\partial_\beta D(b_*,E_*)\,\partial_z D(a_*,E_*).
\end{aligned}
\label{eq:em-manybody-residue}
\end{equation}
Because $\gamma_q(a_*,E_*)$ is independent of $\ell$, the adjacent-separation ratio $e^{-iq}R_{\ell+1,*}(q)/R_{\ell,*}(q)=a_*$ cancels the unknown vertex factor and directly recovers the quasiparticle GBZ point $a_*$.
For instance, in an effective band with direction-dependent damping $h_{\mathrm{eff}}(k)=2J\cos k-i(\gamma_0+\gamma_{\mathrm{odd}}\sin k)$~\cite{Okuma2021Quasiparticle} ($\gamma_0>|\gamma_{\mathrm{odd}}|>0$, $2J>|\gamma_{\mathrm{odd}}|$), opposite-sector collisions occur at $E_\pm(q)=\pm 2\sqrt{J^2-\gamma_{\mathrm{odd}}^2/4}\cos(q/2)-i\gamma_0$ and directly expose the non-Bloch decay radius $|\beta_\pm|=\sqrt{(J+\gamma_{\mathrm{odd}}/2)/(J-\gamma_{\mathrm{odd}}/2)}\ne 1$.

\subsection*{Higher-order density insertions}

Finally, differentiating the Heisenberg evolution under $\widehat H_g$ at fixed initial state gives
\begin{equation}
\begin{aligned}
\left.\partial_g^m\hat c_{x'}(t)\right|_{g=0}
&=m!\,i^m\int_0^t ds_1\cdots\int_0^{s_{m-1}}ds_m\\
&\quad\times[\widehat V(s_m),\cdots[\widehat V(s_1),\hat c_{x'}(t)]\cdots],
\end{aligned}
\label{eq:em-density-insertion}
\end{equation}
where $\widehat V(s)$ evolves under $\widehat H_0$.
Substituting Eq.~\eqref{eq:em-density-insertion} into $G_g(x',x;t)$ expresses the $m$-th order variation as retarded $(m+2)$-point correlators with insertion structure $\hat c\hat c^\dagger\hat n_1\cdots\hat n_m$; when $\left.\partial_g^r\Sigma_g\right|_{g=0}=0$ for $1\le r\le m$, each insertion simply appends $VG_0(z)$, recovering $\chi_{\boldsymbol\ell}^{[m]}$.

% ==================== Supplemental Material ====================
\clearpage
\onecolumngrid
\allowdisplaybreaks[1]
\raggedbottom
\setcounter{secnumdepth}{2}
\setcounter{tocdepth}{1}
\setcounter{section}{0}
\setcounter{subsection}{0}
\setcounter{equation}{0}
\setcounter{figure}{0}
\setcounter{table}{0}
\renewcommand{\thesection}{\Roman{section}}
\renewcommand{\theHsection}{S.\Roman{section}}
\renewcommand{\thesubsection}{\thesection.\arabic{subsection}}
\makeatletter
\renewcommand{\p@subsection}{}
\makeatother
\renewcommand{\theHsubsection}{S.\thesection.\arabic{subsection}}
\renewcommand{\theequation}{S.\arabic{equation}}
\renewcommand{\theHequation}{S.\arabic{equation}}
\renewcommand{\thefigure}{S.\arabic{figure}}
\renewcommand{\theHfigure}{S.\arabic{figure}}

\pdfbookmark[0]{Supplemental Material}{sec:supmat}
\begin{center}
{\large\bfseries Supplemental Material: Exposing Open-Boundary Spectra and Complex Momenta from Bulk Measurements\par}
\vspace{0.8em}
{\normalsize Ao Yang$^{1,2}$ and Chen Fang$^{1}$\par}
\vspace{0.35em}
{\small\itshape
$^1$Beijing National Laboratory for Condensed Matter Physics,\\
and Institute of Physics, Chinese Academy of Sciences, Beijing 100190, China\\
$^2$University of Chinese Academy of Sciences, Beijing 100049, China\par}
\end{center}
\vspace{0.8em}

This Supplemental Material gives the variation-kernel conventions and proofs used in the main text.
It first establishes the one-dimensional outgoing--returning selection rule and spectral readout, then derives the Ronkin criterion and the higher-dimensional exposed-energy result.
Two-dimensional examples distinguish the need for higher-order variations from the separate question of visibility inside the spectrum.
The final section derives the many-body density vertex, proves the local opposite-sector pole statement in \hyperref[sec:end-matter]{End Matter}, and relates higher source derivatives to density insertions, with a direction-dependent-damping example.

% REVTeX's contents formatter does not honor the usual tocdepth filter.
% List main sections here; subsections remain accessible in PDF bookmarks.
\begingroup
\makeatletter
\let\origlsection\l@section
\let\l@subsection\@gobbletwo
\let\l@subsubsection\@gobbletwo
\makeatother
\tableofcontents
\endgroup
\makeatletter\addtocontents{toc}{\protect\let\protect\l@section\protect\origlsection}\makeatother
\clearpage

\section{Variation kernel and one-dimensional outgoing--returning selection}
\label{ssetup:section}

\subsection{Conventions and the retarded kernel}

We use the main-text convention $\langle x|k\rangle=e^{ikx}$ and $H_0=\sum_{x,r}t_r|x\rangle\langle x+r|$, with scalar dispersion $h(k)=\sum_rt_re^{ikr}$.
The lattice spacing and $\hbar$ are unity.
The thermodynamic limit is taken before the long-time limit, at fixed variation order and fixed separation~\cite{Mao2021Boundary}.
For $H_g=H_0+g\sum_nv_n|n\rangle\langle n|$, define $\delta G(x',x;t)=g\left.\partial_gG_g(x',x;t)\right|_{g=0}$ and
\begin{equation}
G_g(x',x;t)=-i\Theta(t)\langle x'|e^{-iH_gt}|x\rangle,\qquad \delta G_\ell(q,t)=\sum_xe^{-iqx}\delta G(x+\ell,x;t).
\label{ssetup:green}
\end{equation}
Duhamel's formula gives
\begin{equation}
\left.\partial_ge^{-iH_gt}\right|_{g=0} =-i\int_0^tds\,e^{-iH_0(t-s)}Ve^{-iH_0s}.
\label{ssetup:duhamel}
\end{equation}
Inserting Bloch states and summing over the initial coordinate yields $\delta G_\ell(q,t)=\delta v_q\,\chi_\ell(q,t)$, where $\delta v_q=gv_q$ with $v_q=\sum_ne^{-iqn}v_n$ and, for $t>0$,
\begin{align}
\chi_\ell(q,t)&=-t\int_0^1d\alpha\int_{\BZ}\frac{dk}{2\pi}\,e^{i(k+q)\ell-it\Phi_q(k,\alpha)},\\
\Phi_q(k,\alpha)&=\alpha h(k)+(1-\alpha)h(k+q).
\label{ssetup:time}
\end{align}
The probe transfers momentum $q$ after the first segment of duration $\alpha t$.
For fixed $\ell$, the interior stationary conditions are
\begin{equation}
h(k_*+q)=h(k_*)=E_*,\qquad \alpha_*\partial_kh(k_*)+(1-\alpha_*)\partial_kh(k_*+q)=0.
\label{ssetup:stationarity}
\end{equation}
These conditions allow complex $k_*$ and $\alpha_*$; their selection by analytic continuation is established below.

The transform $\chi_\ell(q,z)=\int_0^\infty dt\,e^{izt}\chi_\ell(q,t)$ initially converges for $\operatorname{Im}z>B$, where $B=\max_{k\in\BZ}\operatorname{Im}h(k)$.
Writing $t=s+u$ in the Duhamel integral separates the two positive-time integrals and gives
\begin{equation}
\chi_\ell(q,z)=\oint_{|\beta|=1}\frac{d\beta}{2\pi i\beta} \frac{(e^{iq}\beta)^\ell}{[z-h(\beta)][z-h(e^{iq}\beta)]},\qquad \chi_\ell(q,t)=\int_{\mathbb R+i\eta}\frac{dz}{2\pi}e^{-izt}\chi_\ell(q,z),\quad \eta>B.
\label{ssetup:transform}
\end{equation}
All subsequent contour deformations continue this upper-half-plane germ.
A simple pole $R_\ell/(z-E)$ contributes $-iR_\ell e^{-iEt}$; the sign follows from the clockwise closure of the inverse contour for $t>0$.

\subsection{Selected roots, poles, and inherited branch points}
\label{s1d:selection}

Write $h(\beta)=\sum_{r=-M}^Nt_r\beta^r$, with $M,N\ge1$ and $t_{-M}t_N\ne0$.
Of the $M+N$ roots $\beta_j(z)$ of $h(\beta)=z$, exactly $M$ tend to zero as $z=i\eta$ and $\eta\to+\infty$.
As in the main text, define their branch indices by
\begin{equation}
I=\{j:\lim_{\eta\to+\infty}\beta_j(i\eta)=0\},\qquad |I|=M.
\label{s1d:selected}
\end{equation}
These selected labels follow the continued contour; the complementary branches remain unselected even if instantaneous modulus ranks change.
For local returns, $\chi(q,z)=\chi_0(q,z)$, the two pole sets are $\beta_j(z)$ and $e^{-iq}\beta_j(z)$ and inherit the same labels.
Away from collisions, their residue sum is
\begin{equation}
\chi(q,z)=-\sum_{j\in I}\frac{1}{\beta_j\partial_\beta h(\beta_j)} \left[\frac{1}{z-h(e^{iq}\beta_j)}+\frac{1}{z-h(e^{-iq}\beta_j)}\right].
\label{s1d:residue-sum}
\end{equation}
There is no residue at zero, since the contour integrand is $O(\beta^{2M-1})$.

Equivalently, expanding the resolvents in real space expresses the local kernel as the round-trip sum (Eq.~\eqref{eq:round-trip} of the main text)
\begin{equation}
\chi_0(q,z)=\sum_{m\in\mathbb Z}e^{iqm}G_0(-m;z)G_0(m;z),\qquad G_0(x;z)=\oint_{|\beta|=1}\frac{d\beta}{2\pi i\beta}\frac{\beta^x}{z-h(\beta)}.
\label{s1d:round-trip}
\end{equation}
For $\operatorname{Im}z>B$, closing the contour inside $|\beta|=1$ for $x\ge0$ (where the integrand is $O(\beta^{M+x-1})$ at $\beta=0$ and thus has no pole at the origin) and outside $|\beta|=1$ for $x<0$ (where the integrand is $O(\beta^{x-N-1})$ as $|\beta|\to\infty$) yields
\begin{equation}
G_0(x;z)=
\begin{cases}
\displaystyle -\sum_{i\in I}\frac{\beta_i(z)^{x-1}}{\partial_\beta h(\beta_i(z))}, & x\ge0,\\[10pt]
\displaystyle \sum_{j\in I^c}\frac{\beta_j(z)^{x-1}}{\partial_\beta h(\beta_j(z))}, & x<0.
\end{cases}
\label{s1d:g0-residues}
\end{equation}
Substituting Eq.~\eqref{s1d:g0-residues} into Eq.~\eqref{s1d:round-trip}, the $m>0$ and $m<0$ terms each pair a selected root $i\in I$ ($|\beta_i|<1$) with an unselected root $j\in I^c$ ($|\beta_j|>1$).
Summing the geometric series over $m\ge1$ produces
\begin{equation}
\sum_{m\ne0}e^{iqm}G_0(-m;z)G_0(m;z)=-\sum_{i\in I}\sum_{j\in I^c}\frac{1}{\beta_i\beta_j\partial_\beta h(\beta_i)\partial_\beta h(\beta_j)}\left[\frac{e^{iq}\beta_i/\beta_j}{1-e^{iq}\beta_i/\beta_j}+\frac{e^{-iq}\beta_i/\beta_j}{1-e^{-iq}\beta_i/\beta_j}\right],
\label{s1d:geometric-sum}
\end{equation}
which combines with the $m=0$ term $G_0(0;z)^2$ to reproduce the partial-fraction expansion of Eq.~\eqref{s1d:residue-sum}.
In particular, only opposite-label pairs ($i\in I$, $j\in I^c$) enter the geometric series and can generate $q$-dependent scattering poles when $\beta_j(z)=e^{\pm iq}\beta_i(z)$ under analytic continuation.

Suppose distinct simple band roots $a,b$ satisfy $b=e^{iq}a$ and $h(a)=h(b)=E$.
Put $D=\partial_\beta h(a)-e^{iq}\partial_\beta h(b)$ and assume the collision is transverse, $D\ne0$.
Implicit differentiation of the root branches gives
\begin{align}
z-h(e^{iq}a(z))&=\frac{D}{\partial_\beta h(a)}(z-E)+O((z-E)^2),\\
z-h(e^{-iq}b(z))&=-\frac{e^{-iq}D}{\partial_\beta h(b)}(z-E)+O((z-E)^2).
\label{s1d:collision-expansion}
\end{align}
Thus the two contour residues have opposite singular coefficients.
If $\mathbf1_I(a)$ denotes the selected label of the branch through $a$, the net local coefficient is
\begin{equation}
R_{a,b}=\frac{\mathbf1_I(b)-\mathbf1_I(a)}{aD}.
\label{s1d:sector-residue}
\end{equation}
Two selected roots cancel, two unselected roots supply no residue, and opposite labels retain one nonzero pole.
Throughout the regular one-dimensional statements below, coincident collision contributions are assumed not to cancel in their total residue.

A multiple band root gives the other possible finite-energy singularity.
At $h(a)=E_0$, $\partial_\beta h(a)=0$, and $\partial_\beta^2h(a)\ne0$, the two roots split as
\begin{equation}
\beta_\pm(z)=a\pm\sqrt{\frac{2(z-E_0)}{\partial_\beta^2h(a)}}+O(z-E_0).
\label{s1d:root-splitting}
\end{equation}
If their labels agree, the contour encloses both or neither and the combined contribution is analytic.
Opposite labels produce a $(z-E_0)^{-1/2}$ term when the other resolvent factor is locally regular, and hence a $t^{-1/2}e^{-iE_0t}$ background.
In Eq.~\eqref{ssetup:time}, these are the endpoint contributions at $\alpha=0,1$.
This is the same distinction between formal and contributing saddles that appears in single-propagator dynamics~\cite{Longhi2019Probing}.
For coincident factors, the exact zero-transfer identities are
\begin{equation}
g_0(z)=\oint\frac{d\beta}{2\pi i\beta}\frac{1}{z-h(\beta)},\qquad \chi(0,z)=-\partial_zg_0(z),\qquad \chi(0,t)=-t\int_{\BZ}\frac{dk}{2\pi}e^{-ih(k)t}.
\label{s1d:qzero}
\end{equation}
An ordinary visible band saddle therefore has exponent $-3/2$ in $\chi(0,z)$.

\subsection{The vertically exposed OBC spectrum}
\label{s1d:envelope-section}

Ordering roots by modulus, independently of their sector labels, gives the scalar OBC continuum~\cite{Yokomizo2019,Yang2020aGBZ}
\begin{equation}
\sigma_{\OBC}=\{E:|\beta_M(E)|=|\beta_{M+1}(E)|\},\qquad \Sigma^\uparrow=\{E\in\sigma_{\OBC}:E+i\tau\notin\sigma_{\OBC}\ \text{for every }\tau>0\}.
\label{s1d:exposed}
\end{equation}
Let $\mathcal V_q$ denote the noncancelled singularities of $\chi(q,z)$ on the sheet reached by downward vertical continuation from $\operatorname{Im}z>B$.
Root branches and the contour use the same infinitesimal detours when a ray meets a branch point.
A regular exposed point has an isolated pair of distinct simple central roots with a transverse, noncancelled cross collision.
Under these conditions,
\begin{equation}
\Sigma^\uparrow_{\rm reg}\subseteq\bigcup_q\mathcal V_q \subseteq\Sigma^\uparrow-i\mathbb R_{\ge0}.
\label{s1d:envelope}
\end{equation}

\emph{Proof.---}
Along the ray above any target $E$, define
\begin{equation}
\Delta_E(\tau)=\max_{j\in I}\log|\beta_j(E+i\tau)| -\min_{j\notin I}\log|\beta_j(E+i\tau)|.
\label{s1d:gap}
\end{equation}
A visible cross collision or root coalescence has opposite labels and hence $\Delta_E(0)\ge0$.
At large $\tau$, $\Delta_E(\tau)<0$.
At its last zero $\tau_*=\sup\{\tau\ge0:\Delta_E(\tau)\ge0\}$, the largest selected and smallest unselected moduli coincide.
All selected roots are then no larger than the unselected ones, so the coincident moduli are precisely the central pair.
Above $\tau_*$ the sector gap is strict, excluding another OBC energy on that ray.
Thus $E+i\tau_*\in\Sigma^\uparrow$, proving the second inclusion.

Conversely, an exposed OBC point cannot have $\Delta_E(0)<0$, which would imply a strict central gap.
Nor can it have $\Delta_E(0)>0$, which would force a zero at a higher energy and contradict exposure.
Its isolated central pair therefore has opposite labels.
Equal moduli give the real transfer $q=\arg(b/a)$, and Eq.~\eqref{s1d:sector-residue} gives the nonzero pole.
This proves the first inclusion. \hfill\(\square\)

Ordinary coalescing endpoints are included through Eq.~\eqref{s1d:qzero}; other degenerate endpoints may be included as limits of regular exposed points.
The residue sum is algebraic in $z$, so its inverse transform has finitely many exponential factors with algebraic time prefactors.
Consequently, if the upper edge is regular or is approached by regular exposed points,
\begin{equation}
\sup_q\gamma(q)=\max_{E\in\sigma_{\OBC}}\operatorname{Im}E,\qquad \gamma(q)=\limsup_{t\to\infty}t^{-1}\log|\chi(q,t)|.
\label{s1d:growth}
\end{equation}
Exposure guarantees a singular contribution; an exposed energy below the global edge can still be subleading in its particular time trace.

\subsection{Semi-algebraic construction of the sector-sheet atlas and bulk-scattering spectrum}
\label{s1d:semialgebraic}

We now prove that the sector labels $\mathbf1_I$ and the regular bulk-scattering spectrum can be determined semi-algebraically from a finite decomposition of the complex energy plane, justifying the three-step algorithm in the \hyperref[sec:end-matter]{End Matter}.

Write $h(\beta)=\beta^{-M}P(\beta)$, where $P(\beta)=\sum_{r=-M}^Nt_r\beta^{r+M}$ has degree $d=M+N$ and $P(0)=t_{-M}\ne0$.
Let $\mathcal C=\{\beta_s\in\mathbb C^\times:\partial_\beta h(\beta_s)=0\}$ be the finite set of critical points ($|\mathcal C|\le d$) and $\mathcal D=h(\mathcal C)$ the set of critical values (branch points of $h^{-1}$).
Sort the distinct real parts of $\mathcal D$ as $c_1<c_2<\cdots<c_K$ (with $c_0=-\infty$ and $c_{K+1}=+\infty$), and define the $K+1$ open vertical strips
\begin{equation}
S_k=\{z\in\mathbb C:c_k<\operatorname{Re}z<c_{k+1}\},\qquad k=0,\ldots,K.
\label{s1d:strips}
\end{equation}

\emph{Proposition 1 (Global sheet atlas on vertical strips).---}
For each $k\in\{0,\ldots,K\}$, the preimage $\Omega_k=h^{-1}(S_k)$ is the disjoint union of $d$ connected open domains $\Omega_{k,1},\ldots,\Omega_{k,d}\subset\mathbb C^\times$, on each of which $h|_{\Omega_{k,j}}:\Omega_{k,j}\to S_k$ is a biholomorphism with global inverse branch $\beta_{k,j}:S_k\to\Omega_{k,j}$.

\emph{Proof.---}
Since $|h(\beta)|\to\infty$ as $\beta\to0$ ($M\ge1$) and as $|\beta|\to\infty$ ($N\ge1$), the restriction $h:\mathbb C^\times\setminus h^{-1}(\mathcal D)\to\mathbb C\setminus\mathcal D$ is a proper local biholomorphism of degree $d$, and hence a $d$-sheeted covering map.
Each open vertical strip $S_k$ is convex, hence simply connected, and satisfies $S_k\cap\mathcal D=\emptyset$.
By the monodromy theorem, the covering map $h$ is trivial over $S_k$, splitting $h^{-1}(S_k)$ into $d$ disjoint biholomorphic sheets $\Omega_{k,j}$ with global sections $\beta_{k,j}=h|_{\Omega_{k,j}}^{-1}$. \hfill\(\square\)

\emph{Proposition 2 (Invariance of sector labels on each strip sheet and boundary inheritance).---}
Let $B_*=\sum_{r=-M}^N|t_r|\ge\max_{|\beta|=1}\operatorname{Im}h(\beta)$, and choose one reference point $z_k\in S_k$ with $\operatorname{Im}z_k>B_*$ in each strip.
Then:
(i) For any $z\in S_k$, the sector label $\mathbf1_I(\beta_{k,j}(z))$ obtained by downward vertical continuation from $+i\infty$ is constant on $\Omega_{k,j}$ and equals $1$ if $|\beta_{k,j}(z_k)|<1$ and $0$ if $|\beta_{k,j}(z_k)|>1$.
(ii) For any non-critical energy $E\notin\mathcal D$ on a vertical boundary line $\operatorname{Re}E=c_k$ ($1\le k\le K$), under the standard convention that vertical rays bypass critical values on $c_k$ via an infinitesimal right detour into $S_k$, each simple root $a\in h^{-1}(E)$ inherits the sector label of the unique right-hand sheet $\Omega_{k,j}$ whose section satisfies $\lim_{\epsilon\to0^+}\beta_{k,j}(E+\epsilon)=a$.

\emph{Proof.---}
(i) For any $z\in S_k$, the vertical ray $\gamma_z(\tau)=z+i\tau$ ($\tau\ge0$) lies entirely inside $S_k$.
Therefore, the analytically continued branches along $\gamma_z$ are the global sections $\tau\mapsto\beta_{k,j}(z+i\tau)$, which remain in $\Omega_{k,j}$ for all $\tau\ge0$.
In the half-strip $S_k^+=S_k\cap\{\operatorname{Im}z>B_*\}$, the equation $h(\beta)=z$ has no solutions on the unit circle $|\beta|=1$, so the continuous function $z\mapsto|\beta_{k,j}(z)|-1$ cannot vanish on the connected set $S_k^+$.
Consequently, $\operatorname{sgn}(|\beta_{k,j}(z)|-1)$ is constant throughout $S_k^+$; the $M$ sheets that tend to $0$ as $\operatorname{Im}z\to+\infty$ satisfy $|\beta_{k,j}(z_k)|<1$ ($\mathbf1_I=1$), while the $N$ sheets that tend to $\infty$ satisfy $|\beta_{k,j}(z_k)|>1$ ($\mathbf1_I=0$).
(ii) If $\operatorname{Re}E=c_k$ and $E\notin\mathcal D$, the shifted ray $\gamma_{E+\epsilon}(\tau)=E+\epsilon+i\tau$ lies in $S_k$ for every sufficiently small $\epsilon>0$ and stays uniformly away from $\mathcal D$.
As $\epsilon\to0^+$, $\beta_{k,j}(E+\epsilon)$ converges to a unique simple root $a\in h^{-1}(E)$, identifying the label of $a$ with $\mathbf1_I(\Omega_{k,j})$. \hfill\(\square\)

\emph{Proposition 3 (Semi-algebraic characterization of the regular bulk-scattering spectrum).---}
For $u=e^{iq}\ne1$, equal-modulus root pairs $b=ua$ with $h(a)=h(b)=E$ satisfy the polynomial system $Q(a,u)=0$ and $E=h(a)$ [Eq.~\eqref{eq:agbz-polynomial} of the main text], or in real coordinates without $u$,
\begin{equation}
h(a)-E=0,\qquad h(b)-E=0,\qquad |b|^2-|a|^2=0,\qquad a\ne b.
\label{s1d:real-collision-system}
\end{equation}
At any regular candidate $(E,u)$ where $E\notin\mathcal D$ and every colliding pair satisfies $a\partial_\beta h(a)\ne ua\,\partial_\beta h(ua)$, the total residue of $\chi_0(q,z)$ at $z=E$ is given by summing Eq.~\eqref{s1d:sector-residue} over all colliding pairs:
\begin{equation}
R_0(E,u)=\sum_{a:\,h(a)=h(ua)=E}\frac{\mathbf1_I(ua)-\mathbf1_I(a)}{a\partial_\beta h(a)-ua\,\partial_\beta h(ua)}.
\label{s1d:total-residue-sm}
\end{equation}
When the hopping coefficients $t_r$ lie in $\mathbb Q(i)$, the strip boundaries $c_k$, the sheet domains $\Omega_{k,j}$, the collision variety~\eqref{s1d:real-collision-system}, and the nonvanishing condition $R_0(E,u)\ne0$ are all defined by finite boolean combinations of polynomial equations and inequalities in $(\operatorname{Re}\beta,\operatorname{Im}\beta,\operatorname{Re}E,\operatorname{Im}E)$.
By the Tarski--Seidenberg theorem, the regular bulk-scattering spectrum and bulk-scattering root locus are semi-algebraic sets that can be constructed in finitely many algebraic steps (e.g., via cylindrical algebraic decomposition) without numerical path integration.

\section{Spectral readout, three-term model, and Hatano--Nelson reconstruction}
\label{sread:section}

\subsection{Temporal and spatial amplitudes}

Near an isolated selected--unselected collision at $\beta_*$, the numerator in Eq.~\eqref{ssetup:transform} multiplies its pole coefficient by $(e^{iq}\beta_*)^\ell$.
For a resolved component with amplitude $A_\ell=-iR_\ell$, the time-domain readout is therefore
\begin{equation}
\chi_\ell(q,t)=A_\ell e^{-iE_*t} +\sum_s B_{\ell s}t^{-1/2}e^{-iE_st}+\cdots,\qquad A_\ell=(e^{iq}\beta_*)^\ell A_0,\qquad \beta_*=e^{-iq}\frac{A_{\ell+1}}{A_\ell}.
\label{sread:amplitude}
\end{equation}
The sum displays the generic dynamical-saddle-point (DSP) background; its next corrections have powers $t^{-3/2},t^{-5/2},\ldots$.
The real and imaginary parts of $E_*$ determine oscillation and exponential growth, while the complex spatial ratio determines the Bloch phase and modulus.
If several pole components coexist, their temporal amplitudes must be resolved before taking this ratio.
For real $q$, a shift of the integration variable gives
\begin{equation}
\chi_\ell(-q,z)=e^{-iq\ell}\chi_\ell(q,z).
\label{sread:reversal}
\end{equation}
Applying the same readout to the reversed channel returns the partner $e^{iq}\beta_*$.

The centered finite-strength response for a point defect also has an exact resolvent expression.
With $G_g(z)=(z-H_g)^{-1}$, the rank-one identity gives
\begin{equation}
G_g(z)=G_0(z)+\frac{g}{1-gg_0(z)}G_0(z)|0\rangle\langle0|G_0(z),\qquad \widehat\chi_\ell(q,z;g)=\frac{\chi_\ell(q,z)}{1-g^2g_0(z)^2},
\label{sread:finite-g}
\end{equation}
where $\widehat\chi_\ell=\sum_xe^{-iqx}[G_g(x+\ell,x)-G_{-g}(x+\ell,x)]/(2g)$ and $g_0(z)=G_0(0,0;z)$.
Where the dressing factor is analytic and nonzero, it preserves a host pole energy and cancels from adjacent-separation amplitude ratios.
Comparing two probe strengths checks the finite-$g$ correction in the time window used for extraction.

\subsection{Bulk-scattering selection and dynamical readout in the three-term model}
\label{sread:threeterm}

The model in Fig.~\ref{fig:hn-reconstruction} of the main text illustrates why the OBC condition and outgoing--returning selection must be tested separately:
\begin{equation}
h(\beta)=\beta^{-2}+\beta^{-1}+\left(1+\frac{i}{2}\right)\beta^2,\qquad M=N=2.
\label{sthree:dispersion}
\end{equation}
At $q_*=\pi/2$, the collision problem admits a particularly simple analytic reduction.
Writing $b=ia$, the $\beta^{\pm2}$ terms cancel in $h(a)+h(ia)$, so
\begin{equation}
h(a)+h(ia)=(1-i)a^{-1}=2E,\qquad a=\frac{1-i}{2E},\qquad b=ia.
\label{sthree:inversion}
\end{equation}
Substitution into $h(a)=E$ gives the quartic used in \hyperref[sec:end-matter]{End Matter},
\begin{equation}
8E^4+4E^3-(2+i)=0.
\label{sthree:quartic}
\end{equation}
The four roots of this equation are candidate collision energies; their physical roles depend on both modulus ordering and the inherited sector labels.

\begin{figure}[tb]
\centering
\includegraphics[width=\textwidth]{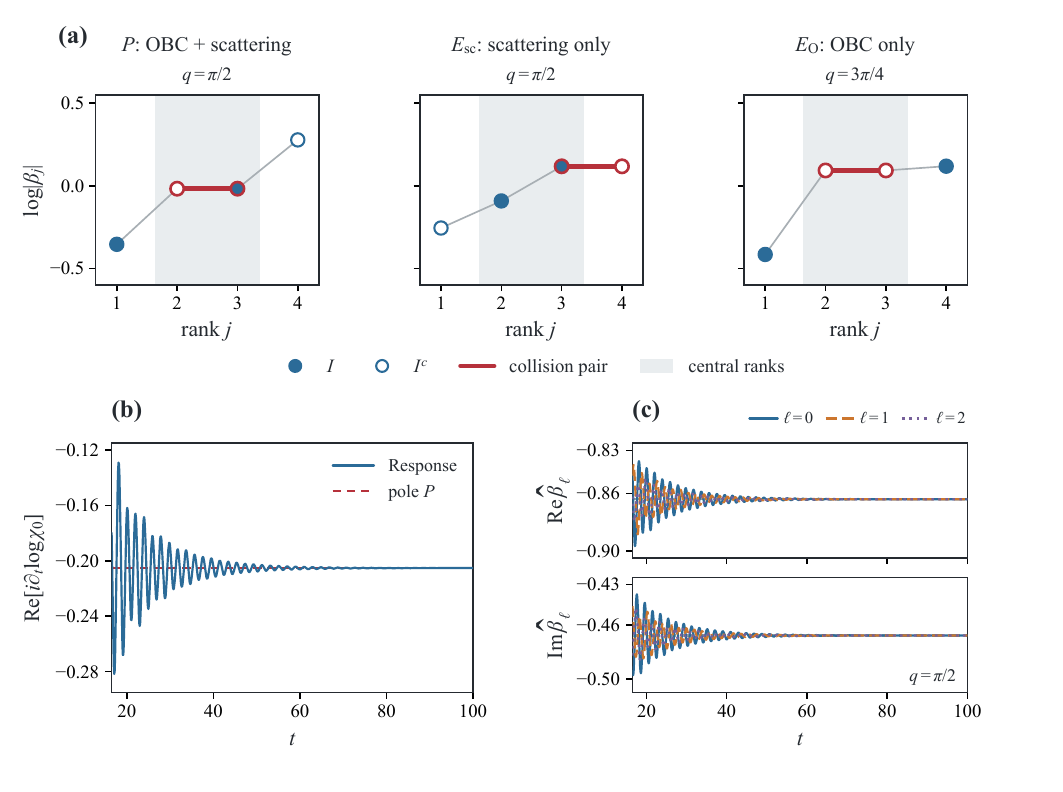}
\caption{\textbf{Root selection and dynamical readout in the three-term model.}
(a) Logarithmic root moduli, ordered by instantaneous magnitude, at $P$ and $E_{\mathrm{sc}}$ for $q=\pi/2$ and at $E_{\mathrm O}$ for $q=3\pi/4$.
Shading marks the central ranks $(2,3)$; filled and open markers denote selected and unselected branches, respectively, and the highlighted link joins the colliding pair.
The three cases distinguish OBC-and-scattering, scattering-only, and OBC-only pairs.
(b) The real part of $E_{\rm read}(t)=i\partial_t\log\chi_0(q_*,t)$ approaches the oscillation frequency of the exposed pole $P$; its growth-rate counterpart is shown in Fig.~\ref{fig:hn-reconstruction}(b) of the main text.
(c) Real and imaginary parts of the spatial readout $\widehat\beta_\ell(t)=e^{-iq_*}\chi_{\ell+1}(q_*,t)/\chi_\ell(q_*,t)$ for $\ell=0,1,2$ approach the same Bloch factor $a_*$.
Horizontal reference lines in (b,c) use the analytic collision energy and root.
The response curves show the unfiltered $g=0$ variation for $16.5\le t\le100$; the separate late-time fit uses $140\le t\le160$.}
\label{sfig:threeterm}
\end{figure}

Figure~\ref{sfig:threeterm}(a) makes the two selection criteria explicit.
At $P$, the colliding roots occupy the central ranks $(2,3)$ and have opposite sector labels, so the pair belongs to the OBC continuum and contributes a scattering pole.
At $E_{\mathrm{sc}}\simeq0.623+0.082i$, the labels remain opposite but the pair occupies ranks $(3,4)$: $\chi_\ell$ contains a scattering pole outside the OBC spectrum.
Conversely, the pair at $E_{\mathrm O}\simeq1.196+0.140i$ occupies the central ranks but both roots are unselected, so it contributes no pole residue despite lying on the OBC spectrum.
These examples explain the distinct OBC-only and scattering-only branches in the main-text spectrum.
Presence in the bulk-scattering spectrum alone does not imply dominance in the long-time signal: the scattering-only pole $E_{\mathrm{sc}}$ is subleading to $P$ in the same $q_*$ channel.

The exposed pole $P$ has $\operatorname{Im}E_*\simeq0.690$, above the highest clean branch point at $\operatorname{Im}E_s\simeq0.604$ and all other poles in this channel.
Its contribution therefore dominates at late times, giving $\chi_\ell(q_*,t)\sim C(q_*)(e^{iq_*}a_*)^\ell e^{-iE_*t}$.
The corresponding instantaneous readouts are
\begin{equation}
E_{\rm read}(t)=i\frac{\partial_t\chi_0(q_*,t)}{\chi_0(q_*,t)},\qquad
\widehat\beta_\ell(t)=e^{-iq_*}\frac{\chi_{\ell+1}(q_*,t)}{\chi_\ell(q_*,t)}.
\label{sthree:instantaneous-readout}
\end{equation}
Figure~\ref{sfig:threeterm}(b) resolves the oscillation frequency, complementing the growth-rate readout in the main text.
The three adjacent-separation ratios in Fig.~\ref{sfig:threeterm}(c) converge to the same complex value, showing that the spatial profile is governed by one Bloch factor.
Together these observables recover both the energy of $P$ and its GBZ pair $(a_*,e^{iq_*}a_*)$ from the bulk response.

{\clr\emph{Numerical evaluation.---}}
Integrating the insertion time analytically gives
\begin{equation}
\chi_\ell(q_*,t)=\int_0^{2\pi}\frac{dk}{2\pi}\,e^{i(k+q_*)\ell}
\frac{e^{-ih(e^{ik})t}-e^{-ih(e^{i(k+q_*)})t}}{i[h(e^{ik})-h(e^{i(k+q_*)})]}.
\label{sthree:quadrature}
\end{equation}
The curves use $8192$ momentum points and the analytic time derivative of this expression, with $\ell=0,1,2,3$.
Doubling the grid to $16384$ changes the response by less than $2.7\times10^{-11}$ relative to $1+|\chi_\ell|$.
A complex-slope fit to $\log|\chi_0|+i\operatorname{unwrap}\arg\chi_0$ and an average of the three spatial ratios over $t\in[140,160]$ give energy and root errors of $8.8\times10^{-10}$ and $2.1\times10^{-9}$, respectively; the analytic values are used only for comparison after extraction.

\subsection{Hatano--Nelson analytic calibration}
\label{shn:analytic}

The Hatano--Nelson chain~\cite{Hatano1996} provides a complementary limit in which the entire OBC continuum is vertically exposed.
For
\begin{equation}
h(\beta)=J(\beta/r+r/\beta),\qquad J>0,\quad r>0,
\label{shn:band}
\end{equation}
the GBZ is $|\beta|=r$ and the OBC continuum is $[-2J,2J]$.
Substituting $\beta=ru$ reduces the continued local integral to that of a reciprocal chain.
With $D(z)=\sqrt{z^2-4J^2}$ fixed by $D(z)\sim z$ in the upper half-plane, the selected-root residue sum gives
\begin{equation}
g_0(z)=\frac{1}{D(z)},\qquad \chi_0(q,z)=\frac{z}{D(z)[z^2-4J^2\cos^2(q/2)]}.
\label{shn:kernel}
\end{equation}
For $0<q<\pi$, put $\Omega=2J\cos(q/2)$ and $a=2J\sin(q/2)$.
The two poles and corresponding incoming Bloch factors are
\begin{equation}
E_\pm=\pm\Omega,\qquad \beta_\pm=\pm r e^{-iq/2},\qquad R_{\ell,\pm}=\frac{(e^{iq}\beta_\pm)^\ell}{2ia},
\label{shn:poles}
\end{equation}
since $D(E_\pm+i0)=ia$ under analytic continuation through the band interior.
Their time-domain contribution is
\begin{equation}
\chi_\ell^{\rm pole}(q,t)=-\frac{r^\ell e^{iq\ell/2}}{2a}
\left[e^{-i\Omega t}+(-1)^\ell e^{i\Omega t}\right].
\label{shn:time}
\end{equation}
Both poles have zero imaginary part, so neither has an exponential advantage over the other.
The late-time response retains two oscillatory components, with an algebraic background inherited from the branch points at $z=\pm2J$.
Resolving the two amplitudes before taking their spatial ratios recovers $\beta_\pm$, while varying $q$ traces the band and GBZ.
The transfer endpoints $q=0,\pi$ involve coincident factors or merging poles and are excluded from the nondegenerate numerical scan below.

\subsection{Finite-probe spectral readout in the Hatano--Nelson chain}
\label{shn:numerics}

\begin{figure}[tb]
\centering
\includegraphics[width=\textwidth]{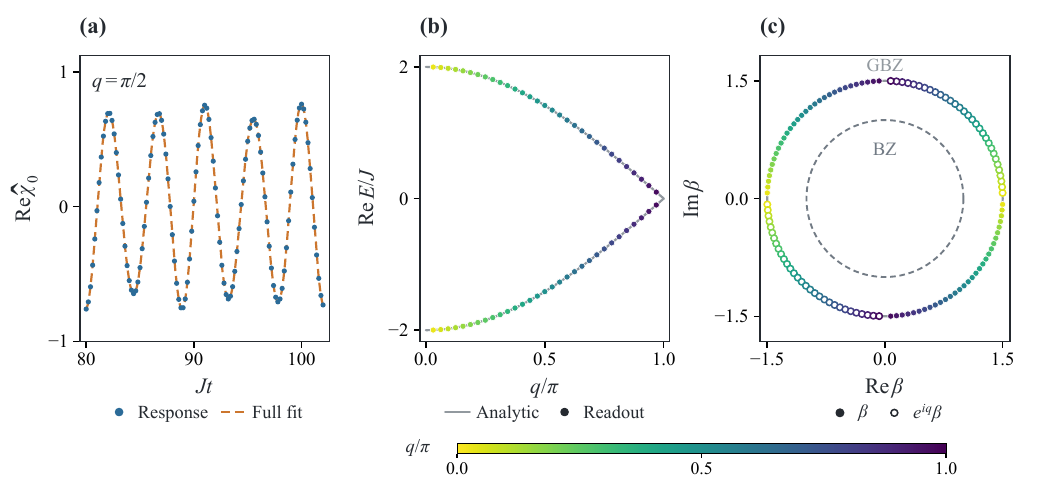}
\caption{\textbf{Finite-probe readout across the Hatano--Nelson band.}
(a) Real part of the unfiltered response $\widehat\chi_0$ at $q=\pi/2$ for $N=1024$, $r=3/2$, and $g/J=0.01$, together with the complete fit containing both pole contributions and the algebraic saddle background.
The displayed interval $80\le Jt\le102$ is a subset of the fitting window $80\le Jt\le240$.
(b) The real parts of the two fitted energies for each of the $31$ sampled transfers $q=m\pi/32$, $m=1,\ldots,31$, follow the analytic branches $E_\pm=\pm2J\cos(q/2)$.
(c) Filled markers are Bloch factors read from the fitted spatial amplitudes; open markers are their partners $e^{iq}\widehat\beta_\pm$, obtained using the known transfer.
Gray curves denote the analytic spectrum and GBZ $|\beta|=3/2$; the dashed circle is the unit BZ.
Color encodes $q/\pi$ in (b,c).
The analytic curves are comparison references, while the reconstruction consists of the displayed discrete estimates.}
\label{sfig:hn}
\end{figure}

Figure~\ref{sfig:hn} tests this two-component readout in a finite periodic chain with a finite-strength onsite probe.
For $H_{\pm g}=H_0\pm g|0\rangle\langle0|$, the input is the centered response
\begin{equation}
\widehat\chi_\ell(q,t;g)=\sum_{x=0}^{N-1}e^{-iqx}
\frac{-i[e^{-iH_gt}-e^{-iH_{-g}t}]_{x+\ell,x}}{2g}.
\label{shn:data}
\end{equation}
We use $N=1024$, $r=3/2$, $g/J=0.01$, and five separations $\ell=0,\ldots,4$; a second probe strength $g/J=0.005$ checks the weak-probe limit.
The representative trace in Fig.~\ref{sfig:hn}(a) retains the oscillations and background of the full finite-$g$ response.
No time or frequency filter is applied.

The two frequencies are resolved by jointly fitting all five spatial channels to
\begin{equation}
\widehat\chi_\ell(q,t;g)\simeq
\sum_{\sigma=\pm}C_{\ell,\sigma}e^{(\gamma_*-i\sigma\omega)t}
+\sum_{p=1/2,\,3/2,\,5/2}\sum_{\sigma=\pm}
B_{\ell,p,\sigma}t^{-p}e^{-i\sigma\Omega_{\rm DSP}t}.
\label{shn:fit}
\end{equation}
The pole and background terms are fitted together, rather than subtracting a prescribed background before extraction.
The frequencies $\omega,\Omega_{\rm DSP}$ and growth rate $\gamma_*$ are fitted variables, with their complex amplitudes obtained by variable projection~\cite{OLearyRust2013}.
The paired-frequency symmetry and saddle powers provide the asymptotic structure of the fit; neither the target energies nor the GBZ radius is imposed.
Each resolved component gives a Bloch factor from the four adjacent-separation amplitude ratios $e^{-iq}C_{\ell+1,\sigma}/C_{\ell,\sigma}$.

Across the $31$ sampled nondegenerate transfers, the energy estimates follow both analytic branches [Fig.~\ref{sfig:hn}(b)], and the spatial readout places the roots on the nonunit GBZ circle [Fig.~\ref{sfig:hn}(c)].
The known-transfer partners complete the displayed pairs without an additional independent measurement.
The largest energy and Bloch-factor errors are $4.55\times10^{-4}J$ and $1.89\times10^{-3}$, respectively, both at the smallest sampled transfer.
This verifies the predicted readout at the sampled channels with finite size and probe strength, while the continuous reference curves and the special limits $q=0,\pi$ follow from the analytic calibration.

{\clr\emph{Numerical evaluation.---}}
The input is evaluated using the exact finite-$N$ rank-one resolvent and de Hoog inverse-Laplace quadrature~\cite{deHoog1982}, with $J=1$ in the calculation.
Fits use $Jt\in[80,240]$ and are checked on $[120,240]$ and at half the probe strength; their maximum relative RMS residual is $1.71\times10^{-5}$.
Acceptance thresholds are $2.5\%$ for the relative RMS, $0.005J$ and $0.002J$ for frequency and growth-rate changes between windows and strengths, and $3\%$ for spatial-ratio scatter and root drift between windows.
All sampled channels satisfy these thresholds.
Independent finite-matrix and Bloch-sum checks, together with joint refinement of size, inverse-transform order, and working precision, test the forward response; their parameters and results are retained with the numerical implementation.

\section{Higher-order variations and the Ronkin criterion}
\label{shd:ordered}

\subsection{Ordered kernels and stationary configurations}

For a scalar finite-range band in $d$ dimensions, define $\mathbf Q_0=0$ and $\mathbf Q_i=\sum_{j=1}^i\mathbf q_j$ for real transfers $\mathbf q_j$.
The resolvent expansion $G_g=G_0\sum_{m\ge0}(gVG_0)^m$ gives
\begin{align}
\left.\frac{1}{m!}\partial_g^mG_g(\mathbf x+\boldsymbol\ell,\mathbf x;z)\right|_{g=0} &=\int_{\BZ^m}\prod_{j=1}^m\left[\frac{d^d\mathbf q_j}{(2\pi)^d}v_{\mathbf q_j}\right] e^{i\mathbf Q_m\cdot\mathbf x}\chi_{\boldsymbol\ell}^{[m]}(\{\mathbf q_j\};z),\\
\chi_{\boldsymbol\ell}^{[m]}(\{\mathbf q_j\};z) &=\int_{\mathbb T^d}\frac{d^d\mathbf k}{(2\pi)^d}\, e^{i(\mathbf k+\mathbf Q_m)\cdot\boldsymbol\ell} \prod_{i=0}^m\frac{1}{z-h(\mathbf k+\mathbf Q_i)}.
\label{shd:kernel}
\end{align}
The coefficient $\chi^{[m]}$ contains no derivative factorial.
For separately labelled static probes, the mixed derivative sums their ordered products:
\begin{equation}
\left.\partial_{g_1}\cdots\partial_{g_m}(z-H_0-\textstyle\sum_jg_jV_j)^{-1}\right|_{\mathbf g=0} =\sum_{\pi\in S_m}G_0V_{\pi(m)}G_0\cdots V_{\pi(1)}G_0.
\label{shd:mixed-derivative}
\end{equation}
Thus a measured static derivative can contain several orderings and transfer assignments.
For $m$ repetitions of one Fourier component, it is $m!$ times the ordered coefficient at that transfer.

Convolution of the $m+1$ retarded propagators gives
\begin{equation}
\chi_{\boldsymbol\ell}^{[m]}(t)=(-i)^{m+1}t^m \int_{\Delta_m}d^m\alpha\int_{\mathbb T^d}\frac{d^d\mathbf k}{(2\pi)^d}\, e^{i(\mathbf k+\mathbf Q_m)\cdot\boldsymbol\ell-it\Phi_m},\qquad \Phi_m=\sum_{i=0}^m\alpha_i h(\mathbf k+\mathbf Q_i).
\label{shd:time-kernel}
\end{equation}
Here $\Delta_m$ is the simplex $\alpha_i\ge0$, $\sum_i\alpha_i=1$, with volume $1/m!$.
At fixed separation, the interior stationary conditions are
\begin{equation}
h(\mathbf k_*+\mathbf Q_i)=E_*\quad(0\le i\le m),\qquad \sum_{i=0}^m\alpha_{i,*}\nabla_{\mathbf k}h(\mathbf k_*+\mathbf Q_i)=\mathbf0.
\label{shd:stationary}
\end{equation}
An isolated nondegenerate contributing saddle gives $t^{(m-d)/2}e^{-iE_*t}$, from $d+m$ Gaussian integrations and the explicit $t^m$.
Repeated transfers and stationary manifolds require separate power counting.
For example,
\begin{equation}
\chi_{\mathbf0}^{[m]}(0,\ldots,0;t) =\frac{(-i)^{m+1}t^m}{m!}\int_{\mathbb T^d}\frac{d^d\mathbf k}{(2\pi)^d}e^{-ih(\mathbf k)t}.
\label{shd:zero-transfer}
\end{equation}

\subsection{Ronkin density as a velocity residual}
\label{sronkin:section}

The Ronkin minimizer selects a common set of Bloch moduli for the equal-energy segments~\cite{Wang2024Amoeba}.
Define
\begin{equation}
R(E,\boldsymbol\mu)=\int_{\mathbb T^d}\frac{d^d\mathbf k}{(2\pi)^d} \log|E-h(\mathbf k-i\boldsymbol\mu)|,\qquad \phi(E)=\min_{\boldsymbol\mu}R(E,\boldsymbol\mu),\qquad \rho_R(E)=\frac{1}{2\pi}\Delta_E\phi(E),
\label{sronkin:definition}
\end{equation}
where $\Delta_E=\partial_{E_R}^2+\partial_{E_I}^2$ and $E=E_R+iE_I$.
Fix $d\ge2$ and assume that the minimum is attained at a finite $\boldsymbol\mu_*$, the nonempty fiber $Z_E=\{\mathbf k:h(\mathbf k-i\boldsymbol\mu_*)=E\}$ has real Jacobian rank two, and $H=\partial_{\boldsymbol\mu}^2R(E,\boldsymbol\mu_*)\succ0$.
These are the interior regularity conditions used in the main text.
Compactness and the rank condition permit a uniform coarea description near the fiber and continuous second parameter derivatives of $R$.
The implicit function theorem gives a smooth minimizing branch; Ronkin convexity makes it the unique global minimum locally in energy.
This density refers to the minimized Ronkin potential; its identification with an OBC density for a specified sample geometry is a separate question.

Write $h_*(\mathbf k)=h(\mathbf k-i\boldsymbol\mu_*)$, $\mathbf v=\nabla_{\mathbf k}h_*$, and introduce the positive fiber measure and its moments,
\begin{equation}
d\nu_E=2\pi\delta^{(2)}(E-h_*)\frac{d^d\mathbf k}{(2\pi)^d},\qquad N=\int d\nu_E,\qquad \mathbf b=\int\mathbf v\,d\nu_E,\qquad \delta^{(2)}(w)=\delta(\operatorname{Re}w)\delta(\operatorname{Im}w).
\label{sronkin:measure}
\end{equation}
Direct differentiation gives
\begin{equation}
H=\int\mathbf v\mathbf v^\dagger d\nu_E\in\mathbb R^{d\times d},\qquad \Delta_E R=N,\qquad R_{\boldsymbol\mu E_R}=-\operatorname{Im}\mathbf b,\qquad R_{\boldsymbol\mu E_I}=\operatorname{Re}\mathbf b.
\label{sronkin:derivatives}
\end{equation}
To justify differentiation through the logarithmic zeros, replace the integrand by $L_\epsilon=\tfrac12\log(|f|^2+\epsilon^2)$, with $f=E-h(e^{\mathbf w})$ and $\mathbf w=\boldsymbol\mu+i\mathbf k$.
For holomorphic variables $\zeta,\xi\in\{E,w_1,\ldots,w_d\}$,
\begin{equation}
\partial_\zeta\partial_{\bar\xi}L_\epsilon =\frac{\epsilon^2(\partial_\zeta f)\overline{\partial_\xi f}} {2(|f|^2+\epsilon^2)^2},\qquad \frac{2\epsilon^2}{(|f|^2+\epsilon^2)^2}\longrightarrow2\pi\delta^{(2)}(f).
\label{sronkin:regularization}
\end{equation}
Since $\partial_Ef=1$ and $\partial_{w_j}f=iv_j$, integrating over the full angular periods removes all total angular derivatives and yields Eq.~\eqref{sronkin:derivatives}.
In particular, the imaginary antisymmetric part of $\int\mathbf v\mathbf v^\dagger d\nu_E$ vanishes after integration.
The coarea coordinates control the $\epsilon\downarrow0$ limit near the fiber; away from it the denominator is bounded away from zero.

Differentiate the minimizing condition $R_{\boldsymbol\mu}=0$ with respect to $e=(E_R,E_I)$.
The envelope Hessian and its trace are
\begin{equation}
\partial_e^2\phi=R_{ee}-R_{e\boldsymbol\mu}H^{-1}R_{\boldsymbol\mu e},\qquad 2\pi\rho_R=N-\mathbf b^\dagger H^{-1}\mathbf b.
\label{sronkin:schur}
\end{equation}
Completing the square gives the residual identity
\begin{equation}
2\pi\rho_R(E)=\min_{\mathbf c\in\mathbb C^d} \int|1-\mathbf c^\dagger\mathbf v|^2d\nu_E,\qquad \mathbf c_{\min}=H^{-1}\mathbf b.
\label{sronkin:residual}
\end{equation}
In two dimensions the fiber consists of finitely many transverse points $\mathbf k_i$, so the coarea formula reduces this to
\begin{equation}
\rho_R(E)=\frac{1}{(2\pi)^2}\min_{\mathbf c\in\mathbb C^2} \sum_i\frac{|1-\mathbf c^\dagger\mathbf v_i|^2}{J_i},\qquad J_i=|\operatorname{Im}(v_{i,x}^*v_{i,y})|.
\label{sronkin:discrete}
\end{equation}
For $d\ge3$, the sum becomes an integral over $Z_E$ with measure
$(2\pi)^{-d}d\mathcal H^{d-2}/\sqrt{\det(AA^{\mathsf T})}$, where $A=\partial_{\mathbf k}(\operatorname{Re}h_*,\operatorname{Im}h_*)$.

\subsection{The finite-order velocity balance}

If $\rho_R(E)>0$, no common complex linear functional maps every equal-energy velocity to one.
In two dimensions, let $V$ have rows $\mathbf v_i^{\mathsf T}$.
Then
\begin{equation}
\operatorname{rank}(V\mid\mathbf1)=\operatorname{rank}V+1.
\label{sronkin:rank}
\end{equation}
Row reduction therefore produces $(\mathbf0^{\mathsf T},1)$.
A basis of the augmented row space uses at most $d+1$ original rows, so this vector can be expressed as
\begin{equation}
\sum_{i=0}^m\alpha_i\mathbf v_i=\mathbf0,\qquad \sum_{i=0}^m\alpha_i=1,\qquad m\le d.
\label{sronkin:balance}
\end{equation}
For a continuous fiber, the same argument applies to the finite-dimensional span of all augmented velocities.
The positive coarea measure and continuity ensure that a zero residual would impose the linear relation on the entire fiber.

The chosen points have common logarithmic moduli $\boldsymbol\mu_*$.
Their successive angular differences define real momentum transfers, and Eq.~\eqref{sronkin:balance} supplies the stationary fractions in Eq.~\eqref{shd:stationary}.
The coefficients may be complex: this establishes a stationary candidate of order at most $d$, with visibility under analytic continuation addressed separately below.

\section{Visibility of vertically exposed energies in higher dimensions}
\label{shd:exposed-section}

Whereas Sec.~\ref{shd:ordered} shows that a positive Ronkin density guarantees a formal stationary velocity balance of order $m\le d$ with generally complex coefficients, determining whether a target energy produces a noncancelled singularity on the continued sheet requires an explicit analytic continuation from $\operatorname{Im}z\gg 1$.
Here we formulate this continuation via the zero-winding central hole of the amoeba and prove that every vertically exposed energy is exposed in an ordered variation kernel of order at most $d$ under regular boundary-contact conditions.

\subsection{Central tori and analytic continuation}

For $f_z(\boldsymbol\beta)=z-h(\boldsymbol\beta)$, let $\mathcal A_z$ be its amoeba: the set of $\boldsymbol\mu$ for which $f_z$ has a zero on $T_{\boldsymbol\mu}=\{e^{\boldsymbol\mu+i\mathbf k}:\mathbf k\in\mathbb T^d\}$.
Amoeba-complement components are convex and have distinct integer winding vectors~\cite{Forsberg2000Amoebas}.
Denote the component with zero winding by $C_z$, if it exists, and define
\begin{equation}
\Sigma_A=\{z:C_z=\varnothing\},\qquad \gamma_A=\sup_{z\in\Sigma_A}\operatorname{Im}z.
\label{shd:central-spectrum}
\end{equation}
This is the central-hole formulation of the amoeba spectrum~\cite{Wang2024Amoeba}, with the normalization $f_z=z-h$ fixed.

Real momentum transfers only rotate the angular coordinates, so every factor in Eq.~\eqref{shd:kernel} is zero-free on the same $T_{\boldsymbol\mu}$ whenever $\boldsymbol\mu\in C_z$.
Convexity gives a zero-free homotopy between any two such tori.
Cauchy--Stokes invariance of the holomorphic integration form therefore makes the period independent of the torus within $C_z$.
A fixed torus remains zero-free in a neighborhood of $z$, so these periods are locally holomorphic and agree on overlaps.
At large positive imaginary frequency they equal the original real-BZ response.
They consequently continue the retarded germ along any path from that domain on which $C_z$ persists.
This is the frequency-domain implementation of analytic contour deformation from $\operatorname{Im}z\gg 1$; gradient flows and intersection weights provide a complementary formulation~\cite{Yang2025EdgeDynamics}.

It also gives the fixed-order growth bound
\begin{equation}
\sup_{\{\mathbf q_j\}}\limsup_{t\to\infty}\frac{1}{t} \log|\chi_{\boldsymbol\ell}^{[m]}(\{\mathbf q_j\};t)|\le\gamma_A,\qquad m\ge1.
\label{shd:fixed-order-bound}
\end{equation}
For $\eta>\gamma_A$, cover a compact part of $\mathbb R+i\eta$ by finitely many fixed-torus neighborhoods.
Their positive denominator gaps bound the periods uniformly in all real transfers; the fixed spatial numerator changes only the constants.
At large $|\operatorname{Re}z|$, the unit torus is admissible and the kernel is $O(|z|^{-m-1})$.
The continued response is therefore integrable on this line, and lowering the inverse contour gives $|\chi_{\boldsymbol\ell}^{[m]}(t)|\le M_{m,\eta,\boldsymbol\ell}e^{\eta t}$.
Taking $\eta\downarrow\gamma_A$ proves Eq.~\eqref{shd:fixed-order-bound}.

\subsection{Boundary conditions and the visibility statement}
\label{shd:exposed-hypotheses}

A point $E_*\in\Sigma_A$ is vertically exposed if $E_*+i\eta\notin\Sigma_A$ for every $\eta>0$.
Assume that for small $\eta>0$ a finite limiting torus is approached along
\begin{equation}
\boldsymbol\mu_\eta=\boldsymbol\mu_*+\eta\mathbf b\in C_{E_*+i\eta},
\label{shd:exposed-torus-path}
\end{equation}
and that its contacts $h(\boldsymbol\theta_j-i\boldsymbol\mu_*)=E_*$ form a nonempty finite set.
For the contact velocities $\mathbf v_j=\nabla_{\mathbf k}h(\boldsymbol\theta_j-i\boldsymbol\mu_*)$, write
\begin{equation}
\mathbf v_j=c_j\mathbf n_j,\qquad B_j=c_j^{-1}\partial_{\mathbf k}^2h(\boldsymbol\theta_j-i\boldsymbol\mu_*),\qquad \xi_j=c_j^{-1}+\mathbf n_j\cdot\mathbf b,
\label{shd:exposed-contact-data}
\end{equation}
where $c_j\ne0$, $\mathbf n_j\in\mathbb R^d$, and require
\begin{equation}
\operatorname{Re}\xi_j>0,\qquad \left.-\operatorname{Im}B_j\right|_{\mathbf n_j^\perp}\succ0.
\label{shd:exposed-regularity}
\end{equation}
For $\mathbf n_j=0$, the curvature condition is imposed on the entire space.
The real-projective form of a nonzero $\mathbf v_j$ follows from the zero-free approach: independent real and imaginary velocity parts would give a rank-two Jacobian, preserving a nearby zero by the implicit function theorem.
The strict opening and transverse curvature are additional boundary assumptions.
They differ from the regular interior-fiber conditions in Sec.~\ref{sronkin:section}.

\emph{Theorem (regular exposed-energy visibility).---}
Under Eqs.~\eqref{shd:exposed-torus-path}--\eqref{shd:exposed-regularity}, there exist $d$ real transfers, allowing zeros, and at least one fixed separation $\boldsymbol\ell$ for which $\chi_{\boldsymbol\ell}^{[d]}$ has a nonremovable singularity at $E_*$ on the branch continued along the upper ray.
Thus variations of order at most $d$ expose $E_*$ in at least one channel.

\subsection{A local contribution on the continued torus}
\label{shd:exposed-local}

\emph{Proof.---}
The exact denominator near contact $j$ is
\begin{equation}
D_j(\mathbf p,\eta)=E_*+i\eta-h(\boldsymbol\theta_j+\mathbf p-i\boldsymbol\mu_\eta),\qquad c_j^{-1}D_j=i\eta\xi_j-\mathbf n_j\cdot\mathbf p-\tfrac12\mathbf p^{\mathsf T}B_j\mathbf p +O(|\mathbf p|^3+\eta|\mathbf p|+\eta^2).
\label{shd:exposed-taylor}
\end{equation}
The boundary conditions imply the uniform local estimate
\begin{equation}
|D_j(\mathbf p,\eta)|\ge a\bigl(\eta+|\mathbf n_j\cdot\mathbf p|+|\mathbf p|^2\bigr)
\label{shd:exposed-uniform-bound}
\end{equation}
for some $a>0$ and sufficiently small $|\mathbf p|,\eta$.
For $\mathbf n_j\ne0$, decompose $\mathbf p$ into $u=\mathbf n_j\cdot\mathbf p$ and $\mathbf v\perp\mathbf n_j$.
When $|u|>K(\eta+|\mathbf v|^2)$, the real linear term dominates for large fixed $K$ and a sufficiently small neighborhood.
In the complementary region, the imaginary opening and transverse quadratic form dominate; the terms containing $u$ and the remainder are absorbed by reducing that neighborhood.
For $\mathbf n_j=0$, the imaginary part gives the estimate directly.

The oriented normals satisfy $0\in\operatorname{conv}\{\mathbf n_j\}$.
Otherwise a separating vector $\mathbf u$ with $\mathbf n_j\cdot\mathbf u>0$ would shift every contact to its free side on $T_{\boldsymbol\mu_*+s\mathbf u}$ at energy $E_*$.
The same local estimate and the compact gap away from contacts keep this torus zero-free.
Interpolating from $(E_*+i\eta,\boldsymbol\mu_*+\eta\mathbf b)$ to $(E_*,\boldsymbol\mu_*+s\mathbf u)$ preserves those strict openings and the zero winding, contradicting $C_{E_*}=\varnothing$.

Choose a positive balance with minimal support:
\begin{equation}
\sum_{i=0}^m\lambda_i\mathbf n_i=0,\qquad \lambda_i>0,\qquad \sum_i\lambda_i=1,\qquad m\le d.
\label{shd:exposed-normal-balance}
\end{equation}
An affine dependence would allow the coefficients to vary until one vanished, contradicting minimality.
Thus these $m+1$ augmented normals are independent, their ordinary rank is $m$, and their only linear relation is proportional to $\boldsymbol\lambda$.
For a zero normal the minimal support consists of that contact alone.
Define
\begin{equation}
S=\sum_i\lambda_i/c_i=\sum_i\lambda_i\xi_i,\qquad \operatorname{Re}S>0,\qquad \alpha_i=\frac{\lambda_i/c_i}{S}.
\label{shd:exposed-fractions}
\end{equation}
The equality cancels the $\mathbf b$ term, so $\sum_i\alpha_i=1$ and $\sum_i\alpha_i\mathbf v_i=0$.

Set $\nu=d-m$ and choose the ordered transfers
\begin{equation}
(\mathbf q_1,\ldots,\mathbf q_d)= (\underbrace{\mathbf0,\ldots,\mathbf0}_{\nu}, \boldsymbol\theta_1-\boldsymbol\theta_0,\ldots,\boldsymbol\theta_m-\boldsymbol\theta_{m-1}).
\label{shd:exposed-channel}
\end{equation}
The local denominator product is $D_0^{\nu+1}\prod_{i=1}^mD_i$.
These zero-transfer insertions make the scaling integral absolutely convergent without changing the active energies or directions.
Split momentum into the normal span and its common orthogonal complement $T$, and put $\mathbf p_N=\eta\mathbf u$, $\mathbf p_T=\sqrt\eta\,\mathbf w$.
With $K_i=B_i|_T$, $s_0=\nu+1$, and $s_i=1$ for $i>0$,
\begin{equation}
\frac{D_i}{c_i\eta}\longrightarrow L_i=i\xi_i-\mathbf n_i\cdot\mathbf u-\tfrac12\mathbf w^{\mathsf T}K_i\mathbf w,\qquad \operatorname{Im}L_i>0.
\label{shd:exposed-scaled}
\end{equation}
Here the normals are expressed in orthonormal coordinates on their $m$-dimensional span.
Equation~\eqref{shd:exposed-uniform-bound} bounds the scaled integrand by
\begin{equation}
C\prod_{i=0}^m(1+|\mathbf n_i\cdot\mathbf u|+|\mathbf w|^2)^{-s_i}.
\label{shd:exposed-majorant}
\end{equation}
Its $\mathbf u$ integral scales as $(1+|\mathbf w|^2)^{-\nu-1}$.
The remaining constant is finite: in $m$ independent normal coordinates, the last linear form has all coefficients nonzero by minimality.
Its integral is bounded by a convolution of $m+1$ rescaled copies of $(1+|x|)^{-1}$; Young's inequality with exponent $(m+1)/m$ and then H\"older's inequality give convergence.
For $m=0$ this step is absent.
The resulting $\mathbf w$ bound is integrable, so dominated convergence yields
\begin{equation}
\chi_{\rm loc}^{[d]}(E_*+i\eta) =\eta^{-1-\nu/2}[C_*+o(1)],\qquad C_*=\left(\prod_i c_i^{-s_i}\right) \int\frac{d^m\mathbf u\,d^\nu\mathbf w}{(2\pi)^d}\prod_iL_i^{-s_i}.
\label{shd:exposed-local-limit}
\end{equation}

The coefficient is explicitly nonzero.
Use the convergent representation
$L_i^{-s_i}=(-i)^{s_i}\int_0^\infty d\tau_i\,\tau_i^{s_i-1}e^{i\tau_iL_i}/\Gamma(s_i)$.
A temporary Gaussian regulator justifies the $\mathbf u$ Fourier integral, which gives $\delta^{(m)}(\sum_i\tau_i\mathbf n_i)$.
Its positive support is $\tau_i=T\lambda_i$, with Jacobian
\begin{equation}
J_{\rm n}=\left|\det\begin{pmatrix}\mathbf n_0&\cdots&\mathbf n_m\\1&\cdots&1\end{pmatrix}\right|^{-1},\qquad K_\lambda=\sum_i\lambda_iK_i.
\label{shd:exposed-jacobian}
\end{equation}
The transverse Gaussian gives $T^{-\nu/2}(2\pi)^{-\nu/2}/\sqrt{\det(iK_\lambda)}$.
The repeated factor contributes $(T\lambda_0)^\nu/\nu!$, leaving $\int_0^\infty dT\,T^{\nu/2}e^{-ST}$.
Therefore
\begin{equation}
C_*= \frac{(-i)^{d+1}J_{\rm n}\lambda_0^\nu\Gamma(1+\nu/2)} {(2\pi)^{\nu/2}\nu!\,c_0^{\nu+1}(\prod_{i=1}^mc_i) \sqrt{\det(iK_\lambda)}\,S^{1+\nu/2}}\ne0.
\label{shd:exposed-coefficient}
\end{equation}
The Gaussian branch is fixed by $\operatorname{Re}(iK_\lambda)\succ0$ and the power of $S$ by $\operatorname{Re}S>0$.
Empty determinants and products are one.
This computes the contribution on the actual continued torus.

\subsection{Excluding cancellation in the full response}

The chosen channel has only finitely many denominator zeros on the limiting torus.
Let the target Bloch point be $\boldsymbol\beta^{(0)}=e^{\boldsymbol\mu_*+i\boldsymbol\theta_0}$.
Choose a polynomial $P(\boldsymbol\beta)$ equal to one there and vanishing to order $L>d+2$ at every other zero.
It can be constructed by multiplying normalized coordinate differences, one distinguishing the target from each other point, raised to the $L$th power.
Near another zero, its weighted contribution is bounded by
\begin{equation}
C\int_{|\mathbf p|<\epsilon}d^d\mathbf p\, \frac{(|\mathbf p|+\eta)^L}{(\eta+|\mathbf p|^2)^{d+1}}=O(1),
\label{shd:exposed-other-contacts}
\end{equation}
using Eq.~\eqref{shd:exposed-uniform-bound} and splitting the radial integral at $\sqrt\eta$.
Away from the zeros the period is bounded, while the target retains Eq.~\eqref{shd:exposed-local-limit}.
Expanding $P=\sum_{\boldsymbol\ell\in F}p_{\boldsymbol\ell}\boldsymbol\beta^{\boldsymbol\ell}$ gives, in the main-text spatial convention,
\begin{equation}
F_P(z)=\sum_{\boldsymbol\ell\in F} p_{\boldsymbol\ell}e^{-i\mathbf Q_d\cdot\boldsymbol\ell} \chi_{\boldsymbol\ell}^{[d]}(\{\mathbf q_j\};z),\qquad F_P(E_*+i\eta)=C_*\eta^{-1-\nu/2}[1+o(1)].
\label{shd:exposed-spatial-isolation}
\end{equation}
At least one member of this finite sum must be singular, proving the theorem. \hfill\(\square\)

For two distinct one-dimensional contacts, $m=d=1$ and the divergence is $\eta^{-1}$, reproducing the opposite-sector pole.
A single quadratic zero-velocity contact instead gives $\eta^{-3/2}$ in the first-order zero-transfer response.
Spatial resolution removes a separate noncancellation assumption for the theorem; the local-return element alone can still contain cancellations.
The statement concerns ordered kernels, with static-probe sums specified by Eq.~\eqref{shd:mixed-derivative}.
General boundary closures beyond the stated contact conditions and pointwise visibility throughout the spectral interior remain open.

\section{Two-dimensional examples}
\label{shd:examples}

\subsection{An edge invisible at first order and recovered at second order}
\label{shd:explicit-model}

Consider the finite-range band
\begin{equation}
h(k_x,k_y)=\tfrac13\cos k_x\sin(3k_x)+\sin k_x\sin k_y +i[\cos(3k_x)+\cos k_y-2].
\label{shd:band}
\end{equation}
On the real torus, $\operatorname{Im}h\le0$, with equality only at $\boldsymbol\theta_i=(2\pi i/3,0)$, $i=0,1,2$.
All three contact energies are zero, with
\begin{equation}
\mathbf v_0=(1,0),\quad \mathbf v_1=(-1/2,\sqrt3/2),\quad \mathbf v_2=(-1/2,-\sqrt3/2),\qquad -\partial_{\mathbf k}^2\operatorname{Im}h(\boldsymbol\theta_i) =D=\begin{pmatrix}9&0\\0&1\end{pmatrix}.
\label{shd:velocities}
\end{equation}
Their sum vanishes, while every convex combination of two different velocities has squared norm $1-3\alpha(1-\alpha)\ge1/4$.
Repeated contacts have norm one.

{\clr\emph{The central edge.---}}
For $\operatorname{Im}z>0$, the unit torus is zero-free with zero winding, so $\gamma_A\le0$.
Suppose a displaced central torus $\boldsymbol\mu_1\in C_0$ existed.
Its gap persists for small $i\tau$, and convexity with $0\in C_{i\tau}$ implies $s\boldsymbol\mu_1\in C_{i\tau}$ for $0\le s\le1$.
Some contact has $c=-\mathbf v_i\cdot\boldsymbol\mu_1>0$, since the velocities span the plane and sum to zero.
Near it,
\begin{equation}
\operatorname{Re}h=\mathbf v_i\cdot\mathbf p+O(|\mathbf p|^2+s|\mathbf p|+s^2),\qquad \operatorname{Im}h=cs-\tfrac12\mathbf p^{\mathsf T}D\mathbf p +O(s|\mathbf p|+s^2+|\mathbf p|^3).
\label{shd:edge-local}
\end{equation}
The implicit function theorem solves $\operatorname{Re}h=0$ along a transverse coordinate $y$.
On that curve $\operatorname{Im}h=cs-\kappa y^2/2+O(s^2+s|y|+|y|^3)$, with $\kappa>0$.
For fixed small $s$, it passes from positive to negative values on scale $\sqrt s$ and therefore takes the value $\tau$ for sufficiently small $\tau>0$.
This contradicts the zero-freeness of $T_{s\boldsymbol\mu_1}$.
Thus $0\in\Sigma_A$ and $\gamma_A=0$.

{\clr\emph{A uniform first-order gap.---}}
For $\Phi=\alpha h(\mathbf k)+(1-\alpha)h(\mathbf k+\mathbf q)$, every point with $\operatorname{Im}\Phi=0$ has $|\nabla\operatorname{Re}\Phi|\ge1/2$.
This holds uniformly for $\alpha\in[0,1]$ and all real $\mathbf q$, including the endpoints.
Put $\mathbf g=\nabla\operatorname{Re}\Phi$ on the real torus and deform it to $\mathbf K=\mathbf k-i\epsilon\mathbf g(\mathbf k)$.
Holomorphy and periodicity give the exact identity
\begin{equation}
\int_{\mathbb T^2}\frac{d^2\mathbf k}{(2\pi)^2}e^{-it\Phi(\mathbf k)} =\int_{\mathbb T^2}\frac{d^2\mathbf k}{(2\pi)^2} \det(1-i\epsilon\partial_{\mathbf k}\mathbf g)\,e^{-it\Phi(\mathbf K)}.
\label{shd:deformed-integral}
\end{equation}
Uniform Taylor expansion gives
$\operatorname{Im}\Phi(\mathbf K)=\operatorname{Im}\Phi-\epsilon|\mathbf g|^2+O(\epsilon^2)$.
By compactness, $|\mathbf g|$ stays bounded below in a neighborhood of the zero-damping set; its complement has strictly negative damping.
One sufficiently small $\epsilon$ therefore gives $\operatorname{Im}\Phi(\mathbf K)\le-\delta$ everywhere, with $\delta>0$ independent of $\alpha,\mathbf q$.
The bounded Jacobian and time-fraction integral imply
\begin{equation}
|\chi_{\mathbf0}^{[1]}(\mathbf q,t)|\le Mt e^{-\delta t},\qquad \sup_{\mathbf q}\gamma^{[1]}(\mathbf q)\le-\delta<0=\gamma_A.
\label{shd:first-order-gap}
\end{equation}
This bounds the full response, including possible complex saddles and insertion-time endpoints.

{\clr\emph{The second-order contribution.---}}
Take $\mathbf q_1=\mathbf q_2=(2\pi/3,0)$.
All three contacts then form stationary configurations with $\alpha_i=1/3$.
The real parts of their shifted bands sum to zero, and their imaginary parts coincide.
Near one contact, with $\mathbf a=(\alpha_1-1/3,\alpha_2-1/3)$ and $V=(\mathbf v_1-\mathbf v_0,\mathbf v_2-\mathbf v_0)$,
\begin{equation}
\Phi=\mathbf p^{\mathsf T}V\mathbf a-\tfrac i2\mathbf p^{\mathsf T}D\mathbf p +O(|\mathbf p|^3+|\mathbf a||\mathbf p|^2),\qquad |\det V|=\frac{3\sqrt3}{2}.
\label{shd:quadratic-phase}
\end{equation}
Performing the momentum Gaussian first gives a positive fraction-space Gaussian with matrix $V^{\mathsf T}D^{-1}V$:
\begin{equation}
\int d^2\mathbf p\,d^2\mathbf a\, e^{-t\mathbf p^{\mathsf T}D\mathbf p/2-it\mathbf p^{\mathsf T}V\mathbf a} =\frac{(2\pi)^2}{t^2|\det V|}.
\label{shd:gaussian}
\end{equation}
The nearby complex momentum saddle is $\mathbf p_*=-iD^{-1}V\mathbf a+O(|\mathbf a|^2)$, so both integrations localize on scale $t^{-1/2}$.
Outside contact neighborhoods, $\operatorname{Im}h<0$ gives exponential suppression.
Near a contact but away from the balancing fractions, the nonzero momentum derivative permits repeated integration by parts, uniformly up to the simplex boundary.
Thus the three cyclic saddles give the complete leading term, with equal coefficients:
\begin{equation}
\chi_{\mathbf0}^{[2]}((2\pi/3,0),(2\pi/3,0);t) =\frac{3i}{|\det V|}+o(1)=\frac{2i}{\sqrt3}+o(1).
\label{shd:plateau}
\end{equation}
Hence $\gamma^{[2]}=\gamma_A=0$.
A constant imaginary gauge shift moves these contacts to nonunit Bloch moduli while leaving the diagonal finite-time kernels unchanged by contour deformation.
Independent divided-difference quadrature approaches the same constant; its grid and convergence records are retained with the numerical calculations.

\subsection{Variation singularities inside a spectrum with nonzero area}
\label{shd:interior-example}

For the separable band
\begin{equation}
h(k_x,k_y)=A\cos k_x+iB\cos k_y,\qquad A,B>0,
\label{shd:separable}
\end{equation}
the central spectrum is the rectangle $[-A,A]+i[-B,B]$.
Indeed, coordinate inversion makes the convex Ronkin function even in each $\mu_j$, so $\boldsymbol\mu=0$ is a minimizer.
Outside the rectangle the unit torus is zero-free and has zero order.
In its interior, the four transverse equal-energy points have velocities $(\pm\sqrt{A^2-a^2},\pm i\sqrt{B^2-b^2})$, for $E=a+ib$.
Equation~\eqref{sronkin:derivatives} then makes the Ronkin Hessian positive definite at zero.
The minimum is unique, excluding the open flat minimum set that a zero-order component would require.
Closedness of $\Sigma_A$ includes the rectangle boundary.

Take $E_*=a+ib$ with $0<a<A$ and $0<b<B$, and choose
\begin{equation}
\mathbf q=(2\arccos(a/A),\,2\arccos(b/B)).
\label{shd:interior-transfer}
\end{equation}
The equal-energy momenta $\pm(\arccos(a/A),\arccos(b/B))$ have opposite complex velocities.
Their formal balance has $\alpha=1/2$.
To check selection under analytic continuation, apply a Feynman parameter and real angular shifts in the initial domain $\operatorname{Im}z>B$:
\begin{equation}
\chi_{\mathbf0}^{[1]}(\mathbf q,z) =\int_0^1du\int\frac{dx\,dy}{(2\pi)^2} \frac{1}{[z-X(u)\cos x-iY(u)\cos y]^2}, \quad \begin{cases} X(u)=\sqrt{a^2+(A^2-a^2)u^2},\\ Y(u)=\sqrt{b^2+(B^2-b^2)u^2}. \end{cases}
\label{shd:interior-feynman}
\end{equation}
Here $u=|2\alpha-1|$.
The $x$ integral is $w/[w^2-X^2]^{3/2}$, with $w=z-iY(u)\cos y$.
Along $z=a+i\eta$, $\eta>b$, its analytically continued square root is
\begin{equation}
\sqrt{w^2-X^2}=i\sqrt{X-w}\sqrt{X+w}.
\label{shd:interior-branch}
\end{equation}
The factors continue from the upper domain with $\operatorname{Re}(X-w)=X-a\ge0$ and $\operatorname{Re}(X+w)=X+a>0$.
They never vanish along the open ray: $X=a$ only at $u=0$, where $\eta>b$ excludes $w=a$.
This gives a regular continued integral until the target, even after the undeformed real torus would meet the spectrum.

Put $\delta=z-E_*$ and $C=(A^2-a^2)/(2a)+i(B^2-b^2)/(2b)$.
The first contact is at $u=x=y=0$, with local denominator
$\delta-Cu^2+ax^2/2+iby^2/2$.
On the inherited branch, its singular integral is
\begin{equation}
\int_0^\infty du\int_{\mathbb R^2}\frac{dx\,dy}{(2\pi)^2} \frac{1}{[\delta-Cu^2+ax^2/2+iby^2/2]^2} =-\frac{i}{4\sqrt{iab}\sqrt C}\,\delta^{-1/2}.
\label{shd:interior-coefficient}
\end{equation}
The quadratic integrals are understood by analytic continuation from their convergence domain with Eq.~\eqref{shd:interior-branch}.
The remaining integration region stays regular, and higher local terms are bounded relative to this leading divergence.
Therefore
\begin{equation}
\chi_{\mathbf0}^{[1]}(\mathbf q,E_*+\delta) =-\frac{i}{4\sqrt{iab}\sqrt C}\,\delta^{-1/2}+O(1).
\label{shd:interior-visible}
\end{equation}
The nonzero coefficient proves visibility throughout this open region of the spectral interior.
These $t^{-1/2}e^{-iE_*t}$ components can be subleading to clean-saddle contributions with growth rate $B$.
The explicit continuation establishes interior visibility in this separable example; general interior coverage requires an additional contour-selection argument.

\section{Many-body Green-function variations}
\label{smb:section}

We derive the density-probe variation used in \hyperref[sec:end-matter]{End Matter} and its local opposite-sector collision residue.
The construction retains the interaction dependence of both the propagator and the probe vertex.
We then explain the density-insertion structure at higher orders and evaluate an effective quasiparticle example.

\subsection{Source convention and dressed density vertex}
\label{smb:source}

Consider a Hermitian, number-conserving fermionic chain with one orbital per unit cell and a translation-invariant unperturbed Hamiltonian $\widehat H_0$, which may contain interactions.
The static probe is $\widehat H_g=\widehat H_0+g\widehat V$, where $\widehat V=\sum_xv_x\hat n_x$, $\hat n_x=\hat c_x^\dagger\hat c_x$, and the corresponding one-particle matrix is $V_{x'x}=v_x\delta_{x'x}$.
To fix the preparation convention, take the equilibrium family
\begin{equation}
\rho_g=Z_g^{-1}e^{-\beta_{\rm th}(\widehat H_g-\mu\widehat N)},\qquad
Z_g=\operatorname{Tr}e^{-\beta_{\rm th}(\widehat H_g-\mu\widehat N)},\qquad
\beta_{\rm th}=T^{-1},
\label{smb:state}
\end{equation}
at fixed $T>0$ and chemical potential $\mu$.
Here $\beta_{\rm th}$ is the inverse temperature, whereas $\beta=e^{ik}$ below is the complex Bloch factor.
Real-time evolution is generated by $\widehat H_g$, so $z$ is the frequency conjugate to physical time without a chemical-potential shift.
The retarded Green function and its Laplace transform are
\begin{equation}
G_g(x',x;t)=-i\Theta(t)\operatorname{Tr}\!\left(\rho_g\{\hat c_{x',g}(t),\hat c_x^\dagger\}\right),\qquad
G_g(x',x;z)=\int_0^\infty dt\,e^{izt}G_g(x',x;t),
\label{smb:green}
\end{equation}
where $\hat c_{x,g}(t)=e^{i\widehat H_gt}\hat c_xe^{-i\widehat H_gt}$.
Since $[\rho_g,\widehat H_g]=0$, this family has time-translation-invariant Green functions.
All source derivatives below include the variation of $\rho_g$.
We use a scalar normal Green function; an isolated-band reduction of a multiorbital system must supply the corresponding projected propagator and probe vertex before using the scalar formulas.

Let $h_{\rm bare}$ be the one-particle matrix of the quadratic part of the zero-probe Hamiltonian, and let $\Sigma_g(z)$ be the retarded self-energy for the specified equilibrium family.
Dyson's equation and the derivative of an inverse operator give~\cite{Hedin1965}
\begin{equation}
\begin{aligned}
G_g^{-1}(z)&=z-h_{\rm bare}-gV-\Sigma_g(z)
=G_0^{-1}(z)-gV-\Delta\Sigma_g(z),\\
\Delta\Sigma_g(z)&=\Sigma_g(z)-\Sigma_0(z),\\
\delta G(z)\equiv g\left.\partial_gG_g(z)\right|_0
&=-gG_0(z)\left.\partial_gG_g^{-1}(z)\right|_0G_0(z)
=gG_0(z)\Gamma_V(z)G_0(z),\\
\Gamma_V(z)&=V+\left.\partial_g\Sigma_g(z)\right|_0.
\end{aligned}
\label{smb:dyson-vertex}
\end{equation}
Thus $G_0$ denotes the full interacting propagator at zero probe, rather than the bare propagator.
The derivative of $\Sigma_g$ describes the feedback of the static source on the interacting medium, including its equilibrium preparation.
For a projected system coupled to a bath, $\Sigma_0$ can be nonzero even for a quadratic total Hamiltonian; the bare-vertex condition is $\partial_g\Sigma_g|_0=0$ for the chosen probe.

The normalization of the momentum-transfer vertex can be fixed on a periodic chain of $L$ cells before taking the thermodynamic limit.
Use $\hat c_x=L^{-1/2}\sum_ke^{ikx}\hat c_k$ and $v_q=\sum_xe^{-iqx}v_x$, so that $V_{k+q,k}=v_q/L$.
Translation invariance at $g=0$ makes the linear response diagonal in the transferred momentum.
For a nonzero probe component $v_q$, define
\begin{equation}
[\Gamma_V(z)]_{k+q,k}=\frac{v_q}{L}\gamma_q(k,z),\qquad
\gamma_q(k,z)=1+\frac{L}{v_q}\left[\left.\partial_g\Sigma_g(z)\right|_0\right]_{k+q,k}.
\label{smb:gamma}
\end{equation}
The factor $\gamma_q$ is dimensionless, and its continuation to complex $k$ is denoted by $\gamma_q(\beta,z)$.
For the scalar zero-probe propagator, write
\begin{equation}
G_0(\beta,z)=\frac{1}{D(\beta,z)},\qquad
D(\beta,z)=z-\varepsilon_0(\beta)-\Sigma_0(\beta,z),
\label{smb:denominator}
\end{equation}
where $\varepsilon_0$ is the bare dispersion.
With $\delta v_q=gv_q$, the momentum-space variation is $[\delta G(z)]_{k+q,k}=gG_0(k+q,z)[\Gamma_V(z)]_{k+q,k}G_0(k,z)$.
At fixed separation $\ell$, Fourier transforming the source coordinate therefore yields
\begin{equation}
\begin{aligned}
\delta G_\ell(q,z)
&\equiv\sum_xe^{-iqx}\delta G(x+\ell,x;z)
=\sum_ke^{i(k+q)\ell}[\delta G(z)]_{k+q,k}\\
&=\delta v_q\,\frac1L\sum_ke^{i(k+q)\ell}G_0(k+q,z)\gamma_q(k,z)G_0(k,z)
\equiv \delta v_q\,\chi_\ell(q,z).
\end{aligned}
\label{smb:fourier}
\end{equation}
Taking $L\to\infty$ gives the contour form
\begin{equation}
\chi_\ell(q,z)=\oint_{\mathcal C_z}\frac{d\beta}{2\pi i\beta}\,
\frac{(u\beta)^\ell\gamma_q(\beta,z)}{D(\beta,z)D(u\beta,z)},\qquad u=e^{iq}.
\label{smb:kernel}
\end{equation}
Initially $\mathcal C_z$ is the unit circle in the upper convergence domain of the retarded transform.
Subsequent contour deformations and root labels refer to a specified analytic continuation from this domain.
In particular, $q$ is the momentum transferred by the probe, while $k$ is the internal propagation momentum; retaining $\ell$ produces the factor $(u\beta)^\ell$ in Eq.~\eqref{smb:kernel}.

\subsection{Local opposite-sector collision and spatial readout}
\label{smb:collision}

Fix $u\ne1$ on the unit circle and a target collision $(a_*,b_*=ua_*,E_*)$, with $a_*\ne0$.
Assume that $D$ is jointly analytic near $(a_*,E_*)$ and $(b_*,E_*)$, that both roots are simple in $\beta$, and that
\begin{equation}
D(a_*,E_*)=D(b_*,E_*)=0,\qquad
D_\beta(a_*,E_*)D_\beta(b_*,E_*)\ne0,\qquad
\mathcal J_*=D_\beta(a_*,E_*)D_z(b_*,E_*)-uD_\beta(b_*,E_*)D_z(a_*,E_*)\ne0.
\label{smb:regularity}
\end{equation}
Subscripts on $D$ denote partial derivatives.
The last condition is transversality of the two moving poles in the integration variable.
Assume also that $\gamma_q$ is jointly analytic near $(a_*,E_*)$ and $\gamma_q(a_*,E_*)\ne0$.
These neighborhoods and the contour approaching the collision are taken on the continued sheet, with no additional singularity entering the local contour deformation.
Let $c_a,c_b\in\{0,1\}$ be the inherited selected-root indicators of the two root branches.

The implicit-function theorem gives analytic roots $a(z)$ and $b(z)$ with $a(E_*)=a_*$, $b(E_*)=b_*$, and
\begin{equation}
a'(E_*)=-\frac{D_z(a_*,E_*)}{D_\beta(a_*,E_*)},\qquad
b'(E_*)=-\frac{D_z(b_*,E_*)}{D_\beta(b_*,E_*)}.
\label{smb:root-derivatives}
\end{equation}
For $\delta=z-E_*$, the two factors that vanish at the collision consequently satisfy
\begin{equation}
\begin{aligned}
D(ua(z),z)&=\frac{\mathcal J_*}{D_\beta(a_*,E_*)}\,\delta+O(\delta^2),\\
D(b(z)/u,z)&=-\frac{\mathcal J_*}{uD_\beta(b_*,E_*)}\,\delta+O(\delta^2).
\end{aligned}
\label{smb:collision-expansion}
\end{equation}
Set $W_\ell(\beta,z)=(u\beta)^\ell\gamma_q(\beta,z)$ and $W_{\ell,*}=W_\ell(a_*,E_*)$.
The two simple poles of the integrand in Eq.~\eqref{smb:kernel}, at $\beta=a(z)$ and $\beta=b(z)/u$, have residues
\begin{equation}
\begin{aligned}
\mathcal P_a(z)
&=\frac{W_\ell(a(z),z)}{a(z)D_\beta(a(z),z)D(ua(z),z)}
=\frac{W_{\ell,*}}{a_*\mathcal J_*}\frac1\delta+O(1),\\
\mathcal P_b(z)
&=\frac{W_\ell(b(z)/u,z)}{b(z)D_\beta(b(z),z)D(b(z)/u,z)}
=-\frac{W_{\ell,*}}{a_*\mathcal J_*}\frac1\delta+O(1).
\end{aligned}
\label{smb:two-residues}
\end{equation}
In the second line, differentiating $D(u\beta,z)$ produces the factor $uD_\beta(b(z),z)$, which combines with $\beta=b(z)/u$ in the measure to give $b(z)D_\beta(b(z),z)$.
The contribution from this collision is therefore
\begin{equation}
\chi_\ell^{(*)}(q,z)=c_a\mathcal P_a(z)+c_b\mathcal P_b(z)+\text{local analytic terms}
=\frac{R_{\ell,*}(q)}{z-E_*}+O(1),\qquad
R_{\ell,*}(q)=\frac{c_a-c_b}{a_*\mathcal J_*}\,(ua_*)^\ell\gamma_q(a_*,E_*).
\label{smb:residue}
\end{equation}
For equal labels the pole coefficients cancel, or neither pole is selected.
For opposite labels, the local residue is nonzero under the stated assumptions.
Analytic variation of the numerator contributes only regular terms beyond its value at the collision, so the vertex changes this residue without shifting the collision energy.
This gives the local opposite-sector pole statement in \hyperref[sec:end-matter]{End Matter}.
As a sign check, $D=z-h(\beta)$ gives $\mathcal J_*=-[h'(a_*)-uh'(b_*)]$; setting $\gamma_q=1$ recovers Eq.~\eqref{s1d:sector-residue}, multiplied by $(ua_*)^\ell$.

A pole term $R_{\ell,*}/(z-E_*)$ contributes $\mathcal A_{\ell,*}e^{-iE_*t}$ to the inverse transform, with $\mathcal A_{\ell,*}=-iR_{\ell,*}$.
For this resolved contribution,
\begin{equation}
u^{-1}\frac{\mathcal A_{\ell+1,*}}{\mathcal A_{\ell,*}}
=u^{-1}\frac{R_{\ell+1,*}}{R_{\ell,*}}=a_*.
\label{smb:readout}
\end{equation}
The unknown vertex factor cancels because it is independent of $\ell$.
If several collision positions share $E_*$, their residues add as $R_\ell^{\rm tot}(E_*,q)=\sum_\alpha R_{\ell,\alpha}(E_*,q)$; frequency resolution alone then does not separate their different spatial factors.
Equation~\eqref{smb:readout} applies to a single resolved spatial component, rather than to an arbitrary sum at the same energy.
It determines a complex Bloch factor; its identification as a GBZ point additionally requires the appropriate OBC correspondence, such as the central-root condition for a scalar finite-range effective band.
The scattering-only examples in Sec.~\ref{sread:threeterm} already show why the latter identification is a separate step.
The proof concerns the stated local collision contribution; intrinsic vertex poles or cuts elsewhere, and their survival in the full kernel or competition in time, are outside this statement.

\subsection{Density insertions and higher source derivatives}
\label{smb:higher}

The density-insertion organization of source derivatives applies to interacting Green functions~\cite{MartinSchwinger1959,Hedin1965}.
Its real-time operator form is most directly displayed by holding an initial state $\rho_0$ fixed while evolving with $\widehat H_g$ after time zero.
Denote the Green function for this switch-on protocol by $\mathcal G_g^{[\rho_0]}(x',x;t)$, to distinguish it from the stationary family in Eq.~\eqref{smb:green}.
In the interaction picture,
\begin{equation}
\hat c_{x',g}(t)=U_I^\dagger(t)\hat c_{x',0}(t)U_I(t),\qquad
U_I(t)=\mathcal T\exp\!\left[-ig\int_0^t ds\,\widehat V_0(s)\right],\qquad
\widehat V_0(s)=e^{i\widehat H_0s}\widehat Ve^{-i\widehat H_0s}.
\label{smb:interaction-picture}
\end{equation}
Expanding the time-ordered and anti-time-ordered factors gives, for $m\ge1$,
\begin{equation}
\left.\partial_g^m\hat c_{x',g}(t)\right|_0
=m!\,i^m\int_{0<s_m<\cdots<s_1<t}ds_1\cdots ds_m\,
[\widehat V_0(s_m),\ldots,[\widehat V_0(s_1),\hat c_{x',0}(t)]\ldots].
\label{smb:nested}
\end{equation}
The earliest insertion appears in the outermost commutator, and the factor $m!$ converts the Taylor coefficient to a derivative with respect to the single amplitude $g$.
At first order this gives
\begin{equation}
\left.\partial_g\mathcal G_g^{[\rho_0]}(x',x;t)\right|_0
=\Theta(t)\int_0^t ds\,\left\langle
\{[\widehat V_0(s),\hat c_{x',0}(t)],\hat c_x^\dagger\}
\right\rangle_0.
\label{smb:fixed-state-response}
\end{equation}
Substituting $\widehat V_0(s)=\sum_yv_y\hat n_y(s)$ exhibits one density insertion at each order.
Expanding the nested commutators and final anticommutator generates retarded combinations with field content $\hat c\hat c^\dagger\hat n_1\cdots\hat n_m$.
These are $(m+2)$-point combinations when each density is counted as one composite insertion, or products of $2m+2$ elementary fermion fields.

For the stationary family, the derivative of the preparation must be included as well.
Writing $\widehat K_0=\widehat H_0-\mu\widehat N$, the thermal derivative at fixed $T$ and $\mu$ is
\begin{equation}
\left.\partial_g\rho_g\right|_0
=-\int_0^{\beta_{\rm th}}d\tau\,\rho_0
\bigl[\widehat V_0(-i\tau)-\langle\widehat V\rangle_0\bigr],\qquad
\widehat V_0(-i\tau)=e^{\tau\widehat K_0}\widehat Ve^{-\tau\widehat K_0}.
\label{smb:state-derivative}
\end{equation}
Thus, with $C_{x'x}(t)=\{\hat c_{x',0}(t),\hat c_x^\dagger\}$, the full equilibrium variation is
\begin{equation}
\left.\partial_gG_g(x',x;t)\right|_0
=\left.\partial_g\mathcal G_g^{[\rho_0]}(x',x;t)\right|_0
+i\Theta(t)\int_0^{\beta_{\rm th}}d\tau\,
\bigl[\langle\widehat V_0(-i\tau)C_{x'x}(t)\rangle_0
-\langle\widehat V\rangle_0\langle C_{x'x}(t)\rangle_0\bigr].
\label{smb:equilibrium-response}
\end{equation}
The ordering of the imaginary-time insertion follows directly from Eq.~\eqref{smb:state-derivative}.
At higher orders, derivatives act on both $\rho_g$ and the Heisenberg operators.
A source contour containing the real-time evolution and the imaginary-time preparation branch organizes these terms as density insertions, with normalization subtracting pieces disconnected from the source-dependent correlator.
This source-connected organization does not require a fully connected cumulant of every elementary fermion field.
In a quadratic system the retarded anticommutator is a c-number, so preparation derivatives vanish by $\operatorname{Tr}(\partial_g^p\rho_g)=0$ for $p\ge1$, without an assumption of Gaussian initial statistics.

The relation to propagation chains can also be seen directly from Dyson's equation.
For two independent static amplitudes $\lambda_a,\lambda_b$ coupled linearly to $V_a,V_b$, define $\Gamma_a=V_a+\partial_{\lambda_a}\Sigma$ and $\Gamma_b=V_b+\partial_{\lambda_b}\Sigma$.
With all factors evaluated at zero source,
\begin{equation}
\partial_{\lambda_b}\partial_{\lambda_a}G
=G_0\Gamma_bG_0\Gamma_aG_0
+G_0\Gamma_aG_0\Gamma_bG_0
+G_0\Gamma_{ab}G_0,\qquad
\Gamma_{ab}=\partial_{\lambda_b}\Gamma_a
=\partial_{\lambda_b}\partial_{\lambda_a}\Sigma.
\label{smb:second-derivative}
\end{equation}
The last term is a higher source vertex, which is not controlled by neglecting the first-order vertex correction alone.
For a single amplitude, if $\partial_g^r\Sigma_g|_0=0$ for $1\le r\le m$, the Taylor coefficient reduces to
\begin{equation}
\frac1{m!}\left.\partial_g^mG_g(z)\right|_0=G_0(z)[VG_0(z)]^m.
\label{smb:ordered-chain}
\end{equation}
Mixed derivatives with respect to distinct amplitudes sum the corresponding insertion orderings.
Resolving those orderings and their momentum transfers gives the propagation-chain structure of Sec.~\ref{shd:ordered}.
When $G_0(\beta,z)=[z-h_{\rm eff}(\beta)]^{-1}$ for a frequency-independent scalar effective band, these chains have the form analyzed there.
For a frequency-dependent self-energy, Eq.~\eqref{smb:ordered-chain} remains a product of dressed propagators; its temporal singularities require the corresponding frequency-dependent analysis.

\subsection{A quasiparticle model with direction-dependent damping}
\label{smb:example}

As an explicit effective-band example, consider the passive asymmetric-hopping self-energy used to model quasiparticle skin effects~\cite{Okuma2021Quasiparticle}.
We take a frequency-independent self-energy over the regime of interest and write
\begin{equation}
\varepsilon_0(k)=2J\cos k,\qquad
\Sigma_0(k)=-i(\gamma_0+\gamma_{\rm odd}\sin k),\qquad
h_{\rm eff}(k)=\varepsilon_0(k)+\Sigma_0(k),\qquad
\gamma_0>|\gamma_{\rm odd}|>0,\quad 2J>|\gamma_{\rm odd}|.
\label{smb:damping-model}
\end{equation}
The real-momentum damping rate is positive, and the total Hermitian many-body spectrum is not being identified with this effective complex band.
For the analytic calibration below, first assume that the self-energy is unchanged by the density probe, so $\gamma_q=1$.
In terms of the complex Bloch factor,
\begin{equation}
\begin{aligned}
h_{\rm eff}(\beta)&=A\beta+B\beta^{-1}-i\gamma_0
=\kappa(\beta/r+r/\beta)-i\gamma_0,\\
A&=J-\gamma_{\rm odd}/2>0,\qquad
B=J+\gamma_{\rm odd}/2>0,\qquad
\kappa=\sqrt{AB},\qquad r=\sqrt{B/A}.
\end{aligned}
\label{smb:hn-map}
\end{equation}
This is the Hatano--Nelson band in Sec.~\ref{shn:analytic}, with its hopping scale replaced by $\kappa$ and its energies shifted by $-i\gamma_0$.
Its two characteristic roots obey $\beta_1\beta_2=B/A=r^2$.
The equal-modulus condition therefore gives the GBZ $|\beta|=r$ and the OBC band $[-2\kappa,2\kappa]-i\gamma_0$.

Take $0<q<\pi$ and define $\Omega_q=2\kappa\cos(q/2)$ and $s_q=2\kappa\sin(q/2)>0$.
Solving $h_{\rm eff}(a)=h_{\rm eff}(ua)$ gives
\begin{equation}
a_\pm=\pm r e^{-iq/2},\qquad b_\pm=ua_\pm=\pm r e^{iq/2},\qquad
E_\pm=\pm\Omega_q-i\gamma_0.
\label{smb:model-collisions}
\end{equation}
The upper-half-plane continuation assigns $(c_a,c_b)=(1,0)$ on the positive branch and $(0,1)$ on the negative branch.
Since $a_\pm\mathcal J_{*,\pm}=\pm2is_q$, Eq.~\eqref{smb:residue} yields the same local coefficient on both branches:
\begin{equation}
R_{\ell,\pm}(q)=\frac{(ua_\pm)^\ell}{2is_q},\qquad
\mathcal A_{\ell,\pm}(q)=-iR_{\ell,\pm}(q)
=-\frac{(\pm r e^{iq/2})^\ell}{2s_q}.
\label{smb:model-residues}
\end{equation}
An independent check follows from the local kernel in Eq.~\eqref{shn:kernel}:
\begin{equation}
w=z+i\gamma_0,\qquad \Delta(w)=\sqrt{w^2-4\kappa^2},\qquad
\chi_0(q,z)=\frac{w}{\Delta(w)[w^2-\Omega_q^2]},
\label{smb:model-kernel}
\end{equation}
where $\Delta(w)\sim w$ at large positive imaginary frequency fixes the retarded branch.
Its continuation through the band interior has $\Delta(\pm\Omega_q+i0)=is_q$, giving $R_{0,\pm}=1/(2is_q)$ as above.
The pole contribution in time is
\begin{equation}
\chi_\ell^{\rm pole}(q,t)
=-\frac{r^\ell e^{iq\ell/2}}{2s_q}\,e^{-\gamma_0t}
\left[e^{-i\Omega_qt}+(-1)^\ell e^{i\Omega_qt}\right].
\label{smb:model-time}
\end{equation}
The remaining branch points are at $z=\pm2\kappa-i\gamma_0$.
Because the two pole terms have the same decay rate, their amplitudes must be resolved before applying Eq.~\eqref{smb:readout}.
The result gives $a_\pm$ and hence
\begin{equation}
|a_\pm|=r=\sqrt{\frac{J+\gamma_{\rm odd}/2}{J-\gamma_{\rm odd}/2}}\ne1.
\label{smb:model-radius}
\end{equation}
Here there are only two characteristic roots, so each equal-modulus collision is also a central-root pair and this radius is the quasiparticle GBZ radius of the specified effective model.
For a locally analytic, nonzero dressed vertex, each residue in Eq.~\eqref{smb:model-residues} acquires its own factor $\gamma_q(a_\pm,E_\pm)$, while the corresponding spatial ratio is unchanged.
This local replacement does not imply that the full kernel in Eq.~\eqref{smb:model-kernel} is multiplied by a constant.
At $q=0$ the collision energies meet the branch points, and at $q=\pi$ the two pole energies coincide; these endpoints are excluded from the nondegenerate calibration.
In particular, at $q=\pi$ and $\gamma_q=1$, the two spatial contributions cancel for odd $\ell$, illustrating why a total same-energy residue cannot generally be used in the single-component ratio.

\end{document}